\documentclass[%
 reprint,
nofootinbib,
 amsmath,amssymb,
 aps,
]{revtex4-2}

\usepackage{graphicx}% Include figure files
\usepackage{dcolumn}% Align table columns on decimal point
\usepackage{bm}% bold math
\usepackage{acronym}
\usepackage[dvipsnames]{xcolor}
\usepackage{hyperref}
\hypersetup{
     colorlinks=true,
     linkcolor=Maroon,
     citecolor=OliveGreen,
     urlcolor=MidnightBlue,
 }
\usepackage[capitalise]{cleveref}

\usepackage{orcidlink}
  \newcommand{\orcid}[1]{\href{https://orcid.org/#1}{\includegraphics[width=10pt]{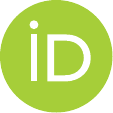}}}

\DeclareMathOperator{\EX}{\mathbb{E}}% expected value

\definecolor{antiquefuchsia}{rgb}{0.57, 0.36, 0.51}
\definecolor{amethyst}{rgb}{0.6, 0.4, 0.8}
\definecolor{amber(sae/ece)}{rgb}{1.0, 0.49, 0.0}
\definecolor{citepink}{RGB}{204,40,120}

\begin{document}

\preprint{APS/123-QED}

\title{Sampling the Universe One Observation at a Time}% Force line breaks with \\

\newcommand{\aei}{\affiliation{Max Planck Institute for Gravitational Physics (Albert Einstein Institute), Am Mühlenberg 1, Potsdam 14476, Germany}}

\author{Arnab Dhani\,\orcid{0000-0001-9930-9101}}
\email{arnab.dhani@aei.mpg.de}
\aei

\author{Jonathan Gair\,\orcid{0000-0002-1671-3668}}%
\aei

\begin{abstract}
Astrophysical inference in gravitational-wave astronomy rests on a single catalog of finite size and carries catalog variance.
Bootstrap resampling has recently been adopted to quantify this in both tests of general relativity and astrophysical population inference.
The standard procedure is bound to the catalog size, and as each observing run enlarges the catalog, the ensemble of resampled datasets must be regenerated and every hierarchical analysis rerun.
We introduce the Poisson bootstrap as a sequential alternative. 
Assigning each event an independent Poisson weight of unit mean removes any reference to the catalog size, so
weights already drawn remain valid and only new events require fresh draws.
We show that the standard bootstrap is a special case of the Poisson bootstrap when conditioned on a
fixed total weight, 
and we derive the bootstrap distributions of the sample mean and variance under both schemes 
for an analytically tractable Gaussian population model.
We apply both methods to a test of the nature of the remnant for the events from GWTC-4 and GWTC-5, 
and show that the bootstrap distributions from both methods are similar. 
\end{abstract}

\maketitle

%\tableofcontents

\section{Introduction}
\label{sec:introduction}
Any inference about a population from a finite set of observations rests on that sample being
a faithful representation of reality.
Yet, any given sample is subject to peculiarities of its own and every estimate built from it inherits them. 
Thus, controlled terrestrial experiments repeat the measurement until
the scatter across trials is measured.
However, when we look up at the sky, we are at the mercy of the whims of the Universe,
and in \ac{GW} astronomy inference rests on a single catalog of finite size.

A finite catalog carries catalog variance---the detected
events need not represent the underlying population faithfully, so the
population-level parameters inferred from one catalog can differ appreciably
from those a second, equally valid catalog would have yielded.\footnote{Catalog
variance is distinct from selection effects. 
The latter arise because detected events are not a fair draw from the population, 
and hierarchical Bayesian inference accounts for them through the term $\xi(\bm{\lambda})$ in
\cref{eq:hierarchical}~\cite{Mandel:2018mve,Vitale:2020aaz}; 
the former persists even when selection is modeled perfectly.} 
How do we then ensure that our inference is robust?

Two broad strategies address this in \ac{GW} astronomy. 
The first asks whether the inferred population remains consistent with the observed sample by
simulating mock catalogs from the posterior predictive distribution and
comparing them against the data~\cite{Romero-Shaw:2022ctb,Farah:2023vsc,Vitale:2025lms,Mould:2026sww,Callister:2021fpo}. 
These methods are model dependent since the mock catalogs are drawn from the fitted population model, 
and they probe consistency within that model rather than the variability of the data
themselves. 
The second strategy works directly with the observed events and
invokes no population model. 
The bootstrap~\cite{Efron:1979} belongs to this class. 
It is an umbrella term for a family of resampling techniques that
estimate the sampling distribution of an estimator empirically, 
and it is built for precisely the situation astronomy presents, 
i.e., repeated draws from the population being impossible, the sampling distribution cannot be assembled
directly, so one substitutes the empirical distribution of the observed events
for the population and resamples from that instead.
\textcite{Pacilio:2023uef} introduced the standard version of this
procedure---resampling with replacement---to \ac{GW} astronomy, using it to place
confidence intervals on estimators employed in parameterized tests of the remnant~\cite{Brito:2018rfr,Ghosh:2021mrv,Maggio:2022hre,Pompili:2025cdc}.
Subsequently, it was applied by the \ac{LVK} Collaboration~\cite{LIGOScientific:2014pky,VIRGO:2014yos,KAGRA:2020tym} 
in the recent \acp{GWTC}~\cite{LIGOScientific:2026wpt,LIGOScientific:2026oim}. 
Recently, \textcite{Corelli:2026thw} provided a data-driven estimate of the catalog variance of \ac{GW}
populations. 

Resampling with replacement draws the event multiplicities from a multinomial distribution,
which constrains the sum of the weights to the catalog size.
Importantly, weights drawn for $N$ events do not form part of a valid draw for $N' > N$.
Therefore, as the catalog evolves, every bootstrap realization must be regenerated and the entire analysis rerun, 
making the process inefficient, computationally expensive, and wasteful. 
This could be a potentially prohibitive limitation if one wants to adopt the analysis of~\textcite{Corelli:2026thw} 
to each update of the \acp{GWTC}. 
With growing \ac{GW} catalogs in mind, a number of recent works have focused on developing strategies for sequentially updating inference as new data arrive~\cite{Wolfe:2026dcq,Wouters:2026nbh,Papadopoulos:2026azr}.

We propose assigning weights to each event using a $\mathrm{Poisson}(1)$ distribution which requires no knowledge of the full catalog,
allowing estimates to be updated as new events arrive~\cite{HANLEY200657}. 
The two methods are closely related as conditioning the Poisson weights on the total count recovers the
multinomial distribution.
The key distinction between the two methods is that, for the standard bootstrap, the size of each bootstrap realization is a constant.
In contrast, assigning weights using a $\mathrm{Poisson}(1)$ distribution makes the resampled catalog size a variable 
following a $\mathrm{Poisson}(N)$ distribution, where $N$ is the size of the original catalog. 
Still, the average size of a bootstrap realization is $N$. 
Equivalently, the Poisson bootstrap can be interpreted as a bootstrap over a fixed observing time, i.e., each Poisson realization is the catalog one would obtain by repeating the \ac{LVK} observing runs, for the same duration, in a different Universe whose population is given by the events we have already observed.
Furthermore, since the total number of observable events in the Universe is not fixed and is well described by a Poisson process, Poisson bootstrap has also been used to assign uncertainty to event counts~\cite{Sadiq:2021fin,Sadiq:2023zee,Sadiq:2024xsz,Sadiq:2025aog,Sadiq:2025vly,Dent:2026bmy}.

We derive the bootstrap distributions of the sample mean and variance under both, 
first for a simple worked example and then for a test of \ac{GR}, finding that they agree to $\mathcal{O}(1/N)$. 
We apply it to the \texttt{pSEOB} test, which examines the nature of the merger remnant for the events of \ac{GWTC}-4 (17 events) and \ac{GWTC}-5 (31 events).
These events are selected from the full catalog by requiring detection in at least two detectors, a false-alarm rate of $\leq 10^{-3}\,\mathrm{yr}^{-1}$, and a signal-to-noise ratio greater than 8 in each of the inspiral and post-inspiral portions of the signal~\cite{LIGOScientific:2026oim}.
We find that with even a few tens of observations, both methods produce very similar bootstrap distributions. 
Because the \ac{GWTC}-4~\cite{LIGOScientific:2025slb} events form a subset of \ac{GWTC}-5~\cite{LIGOScientific:2026sit,LIGOScientific:2026wfs}, the Poisson bootstrap updates the \ac{GWTC}-4 analysis by adding only the 14 new events, so the additional cost of the \ac{GWTC}-5 analysis is ${\approx} 45\%$ of the corresponding multinomial cost. 
More generally, the cost of each update scales with the number of new events rather than with the size of the catalog.

The remainder of the paper is organized as follows. 
\Cref{sec:bootstrap} introduces the two bootstraps and the sequential updating that distinguishes them. 
\Cref{sec:example} derives their distributions for a simple example, and 
\cref{sec:gw_example} carries those results over to a \ac{GW} test of \ac{GR}. 
\Cref{sec:quantiles} applies the machinery to the \ac{GR} quantile for a generic test of \ac{GR}, and 
\cref{sec:analysis_gwtc} specializes to the pSEOB test, analyzing the events of \ac{GWTC}-4 and \ac{GWTC}-5.
We conclude in \cref{sec:conclusion}.

\section{Bootstrap}
\label{sec:bootstrap}
Consider a catalog of $N$ \ac{GW} events whose source parameters
$\{\bm{\vartheta}_i\}_{i=1}^{N}$ are drawn from a population described by the
probability density $p(\bm{\vartheta} | \bm{\lambda})$, where $\bm{\lambda}$
denotes the hyperparameters characterizing that population. For data
$\mathcal{D} = \{d_i\}_{i=1}^{N}$, the rate-marginalized hierarchical likelihood is
\begin{equation}
	\begin{aligned}
		\mathcal{L}(\mathcal{D} | \bm{\lambda}) &= \frac{1}{\xi(\bm{\lambda})^N} \prod_{i=1}^N \int d\bm{\vartheta}_i \, p(d_i | \bm{\vartheta}_i) \, p(\bm{\vartheta}_i | \bm{\lambda}) \\
			&\equiv \frac{1}{\xi(\bm{\lambda})^N} \prod_{i=1}^N p(d_i | \bm{\lambda}) \, ,
	\end{aligned}
	\label{eq:hierarchical}
\end{equation}
where $p(d_i | \bm{\vartheta}_i)$ is the single-event likelihood,
$p(d_i | \bm{\lambda})$ is the contribution of the $i-$th event to the hierarchical
likelihood, and $\xi(\bm{\lambda})$ is the detectable fraction of the population,
which reduces to unity in the absence of selection effects.

\subsection{Standard bootstrap}
As applied in \ac{GW} astronomy, the standard bootstrap constructs $N_B$ resampled catalogs, 
each built by drawing $N$ events from the original catalog with replacement. 
We label the realizations by $x = 1, \ldots, N_B$ and write the $x-$th resampled catalog as
$\mathcal{D}^{(x)} = \{d_i^{(x)}\}_{i=1}^{N}$.
Evaluating the population likelihood on this catalog gives
\begin{equation}
	\begin{aligned}
		\mathcal{L}(\mathcal{D}^{(x)} | \bm{\lambda}) &= \frac{1}{\xi(\bm{\lambda})^{\sum_i w_i^{(x)}}} \prod_{i=1}^N p(d_i^{(x)} | \bm{\lambda}) \\
			&= \frac{1}{\xi(\bm{\lambda})^{\sum_i w_i^{(x)}}} \prod_{i=1}^N p(d_i | \bm{\lambda})^{w_i^{(x)}} \, ,
		\label{eq:bootstrap_likelihood}
	\end{aligned}
\end{equation}
where $w_i^{(x)}$ counts the multiplicity of event $i$ in the $x-$th realization,
and the weight vector $\bm{w}^{(x)} = \{w_i^{(x)}\}_{i=1}^{N}$ satisfies
$\sum_{i=1}^N w_i^{(x)} = N$. 
The second line makes
explicit that resampling the catalog amounts to raising each single-event
contribution to an integer power.
We recover the original likelihood for $\bm{w}^{(x)} = (1, 1, \ldots, 1)$ (Eq.~\eqref{eq:hierarchical}). 
The scatter of the inferred $\bm{\lambda}$ across the $N_B$ realizations
estimates the sampling variance of the measurement.

Drawing $N$ events independently from a fixed catalog makes each weight vector multinomial.
Assigning every observation the same probability of being drawn, 
we generate the realizations by sampling
\begin{equation}
	\bm{w}^{(x)} \sim \mathrm{Multinomial}\!\left(N, \{1/N\}_{i=1}^{N}\right) \, ,
	\qquad x = 1, \ldots, N_B \, ,
	\label{eq:multinomial}
\end{equation}
independently for each $x$.
We refer to this procedure as the \emph{multinomial bootstrap} in the remainder
of the paper.

We emphasize two features of this construction. 
First, the size of each resampled catalog is a choice made by the analyst rather than 
a requirement of the method.
Second, the weights are integer valued.
This implies that if the inferences from the original dataset are driven by outlier events, 
the resulting ensemble of bootstrap estimates can be multimodal, 
with the modes corresponding to whether or not those events are present in a given realization.

The most consequential limitation of the multinomial bootstrap for \ac{GW}
astronomy, however, is that its estimates cannot be updated sequentially.
\Cref{eq:multinomial} is tied to a fixed catalog size: both the number
of trials and the individual draw probabilities depend on $N$. 
A set of counts drawn for $N$ events is not a partial realization of a fair draw from a set with
$N' > N$ events, and the weights must be regenerated from scratch whenever the
catalog grows.

Because every realization requires a full hierarchical analysis, regenerating the
ensemble is expensive, and prohibitively so for large catalogs or costly
per-event likelihoods. 
\textcite{Pacilio:2023uef} introduced bootstrap resampling
to \ac{GW} astronomy and applied it to a test of \ac{GR} using ten
events from GWTC-3. 
The LVK Collaboration subsequently adopted the same method to
quantify the sampling variance of that test with 17 and 31 events from GWTC-4 and
GWTC-5 respectively, and since the earlier realizations could not be reused, the full ensemble had
to be regenerated and every analysis rerun. 
Likewise, \textcite{Corelli:2026thw}
performed a population analysis of GWTC-4 using 700 bootstrap realizations, and
extending that analysis to a later catalog would require repeating the
calculation rather than updating it. With catalogs now growing by more than a
hundred events per observing run, this cost scales unfavorably.

\subsection{Poisson bootstrap}
\label{subsec:poisson}
We propose an alternative that draws the bootstrap weights independently and
updates the resulting estimates sequentially.

\Cref{eq:multinomial} generates the weights by fixing $x$ 
and drawing the full vector $\bm{w}^{(x)}$ at once. 
Consider instead fixing an event $i$ and following its weight across realizations. 
The counts $\{w_i^{(x)}\}_{x=1}^{N_B}$ then follow independent draws from the marginal of
Eq.~\eqref{eq:multinomial},
\begin{equation}
	w_i^{(x)} \sim \mathrm{Binomial}(N, 1/N) \, .
	\label{eq:binomial}
\end{equation}
This suggests generating the weights event by event across realizations. 
However, doing so replaces the multinomial joint distribution over 
$\bm{w}^{(x)}$ with a product of its marginals,
resulting in resampled catalogs that no longer contain exactly $N$ events.
In exchange, it decouples the events, which is precisely what a sequentially updatable scheme requires. 
Nevertheless, \cref{eq:binomial} still refers to the catalog size through its parameters, 
requiring knowledge of $N$ before drawing a single weight.

Happily, that dependence vanishes in the large-catalog limit. 
Since $\lim_{N \to \infty} \mathrm{Binomial}(N, 1/N) = \mathrm{Poisson}(1)$, we instead
assign every observation an independent weight
\begin{equation}
	w_i^{(x)} \sim \mathrm{Poisson}(1) \, ,
	\label{eq:poisson}
\end{equation}
which requires no prior knowledge of the total number of
observations~\cite{HANLEY200657}. 
We call this the \emph{Poisson bootstrap}. 
Each event now carries its own set of $N_B$ weights, which is drawn just once and
when new events enter the catalog we draw weights only for them,
folding the corresponding factors into \cref{eq:bootstrap_likelihood}.
The contributions of the earlier events remain unchanged. 

The two methods are related as follows:
conditioning a set of independent $\mathrm{Poisson}(1)$ weights on $\sum_i w_i^{(x)} = N$
gives \cref{eq:multinomial}. i.e., 
\begin{equation}
	\left. \bm{w}^{(x)} \middle| \left(\sum_{i=1}^N w_i^{(x)} = N\right) \right. \sim 
		\mathrm{Multinomial}\!\left(N, \{1/N\}_{i=1}^{N}\right)
	\label{eq:conditioning}
\end{equation}
The Poisson bootstrap thus departs from the multinomial bootstrap only in allowing 
the size of each resampled catalog to fluctuate. 
The total weight $\sum_i w_i^{(x)}$ follows a $\mathrm{Poisson}(N)$ distribution, 
so each realization contains $N$ events on average with a fractional deviation of $1/\sqrt{N}$. 
Hence, the two procedures converge as the catalog grows.

\subsection{Bayesian bootstrap}
We take a brief detour to discuss a related bootstrap approach, known as the \emph{Bayesian bootstrap}~\cite{Rubin1981}.
We can interpret the bootstrap likelihood of \cref{eq:bootstrap_likelihood} abstractly as the \ac{GW} likelihood conditioned on some weight vector. 
These weights are typically multinomial- or Poisson-distributed for resampling purposes and are consequently non-negative-valued integers. 
In this perspective, the catalog-variance-marginalized astrophysical population inference of \textcite{Corelli:2026thw} is \cref{eq:bootstrap_likelihood} marginalized using a multinomial-weight prior.
However, one can assign one's favorite choice of prior to the weights, with a particularly tempting version being a generalization to non-negative real numbers.

In this extension, the multinomial distribution generalizes to the Dirichlet distribution, with the weights drawn from $\bm{w} \sim \mathrm{Dirichlet(\bm{\alpha})}$.
The likelihood is no longer directly conditioned on the weights, but rather conditioned on the Dirichlet concentration parameter $\bm{\alpha}$, which is typically chosen to be a unit vector. 
This generalized version is still tied to the catalog size since the weights sum to it, but it has the advantage that the estimator's distribution across the bootstrap samples is smoother, particularly for small catalog sizes containing an outlier, because the probability of assigning zero weight to any event is vanishingly small.

Following the same line of thought, the Poisson distribution can be generalized to the Gamma distribution, with the weights drawn from $\bm{w} \sim \mathrm{Gamma}(\bm{\alpha}, 1)$, where $\bm{\alpha}$ is the same concentration parameter as above.
For unit $\bm{\alpha}$, it reduces to the continuous weight version of $\mathrm{Poisson(1)}$.

We do not explore the Bayesian bootstrap in further detail in this work and leave potentially interesting consequences for the future.

\section{Simple example}
\label{sec:example}
Before turning to \ac{GW} populations, we compute the multinomial and Poisson
bootstrap distributions of two familiar estimators for a simple, well-understood problem. 
Besides illustrating the two procedures, this example introduces the
main equations that we later carry over to the \ac{GW} case.

Consider $N$ independent and identically distributed observations
$\{x_i\}_{i=1}^{N}$ of a random variable $X$ drawn from an unknown population.
The sample mean and unbiased sample variance for this population are
\begin{equation}
	\bar{x} = \frac{1}{N} \sum_{i=1}^N x_i \, ,
	\qquad
	s^2 = \frac{1}{N-1} \sum_{i=1}^N \left( x_i - \bar{x} \right)^2 \, .
	\label{eq:sample_estimators}
\end{equation}
However, the peculiarities of the particular sample in hand 
displace both from their true values.
In such situations, 
repeating the experiment many times would trace out the sampling distribution of each
estimator, whose width sets the uncertainty we should attach to a single measurement.
For the mean this width follows analytically, $\mathrm{Var}[\bar{x}] = \sigma^2 / N$, where $\sigma^2$ is the variance of the underlying population
and $s^2 / N$ estimates it from the sample. 
Importantly, when we cannot repeat the experiment---the situation a \ac{GW} catalog
always presents---we turn to the bootstrap method instead to estimate the sampling variance. 
We therefore ask how faithfully the multinomial and Poisson bootstrap distributions of $\bar{x}$ 
and $s^2$ reproduce their true sampling distributions.

Throughout, we hold the observations fixed---since we have only a single measurement and cannot repeat the experiment---
and treat only the weights as random,
so that every expectation below runs over bootstrap realizations rather than over
the population. 
We abbreviate the single-sample estimate of the sampling variance
of the mean as $\widehat{\mathrm{Var}}[\bar{x}] \equiv s^2 / N$, and write the
central moments of the observed sample as
$\mu_p = N^{-1} \sum_{i=1}^N (x_i - \bar{x})^p$.
Throughout the derivations, we will use properties of the multinomial distribution that are listed in \cref{sec:properties_multinomial}.

\subsection{Multinomial case}
\subsubsection{Distribution of sample mean}
We rewrite the sample mean from \cref{eq:sample_estimators} as a weighted sum 
in terms of the bootstrap multiplicity,
\begin{equation}
	\bar{x}_B = \frac{1}{N} \sum_{i=1}^N w_i x_i \, ,
	\qquad
	\bm{w} \sim \mathrm{Multinomial}\!\left(N, \{1/N\}_{i=1}^N\right) \, ,
	\label{eq:mean_multinomial}
\end{equation}
whose random variable is $\bm{w}$. 
The sum $\bar{x}_B$ is asymptotically normal due to the central limit theorem, 
and therefore, its first two moments determine the bootstrap distribution completely. 

The first moment follows immediately,
\begin{equation}
	\EX[\bar{x}_B] = \frac{1}{N} \sum_i \EX[w_i] x_i = \bar{x} \, ,
\end{equation}
placing the bootstrap distribution on the observed sample mean. 
For the second moment,
\begin{equation}
	\begin{aligned}
		\mathrm{Var}[\bar{x}_B] &= \frac{1}{N^2} \sum_{i,j}^N \mathrm{Cov}[w_i, w_j] \, x_i x_j \\
			&= \frac{1}{N^2} \left[ \left(1 - \frac{1}{N}\right) \sum_{i=1}^N x_i^2 - \frac{1}{N} \sum_{i \neq j}^N x_i x_j \right] \\
			&= \frac{1}{N^2} \left[ \sum_{i=1}^N x_i^2 - N \bar{x}^2 \right] 
			= \frac{N-1}{N} \widehat{\mathrm{Var}}[\bar{x}] \, ,
		\label{eq:var_mean_multinomial}
	\end{aligned}
\end{equation}
where the second line uses the properties of the multinomial distribution enumerated above, and
the third line uses $\sum_{i \neq j} x_i x_j = N^2 \bar{x}^2 - \sum_i x_i^2$.
The multinomial bootstrap therefore reproduces the textbook sampling variance of
the mean, modulo a factor $(N-1)/N$. 
The full distribution is represented by
\begin{equation}
	\bar{x}_B \sim \mathcal{N}\!\left(\bar{x}_B \,\middle|\, \bar{x}, \, \frac{N-1}{N} \widehat{\mathrm{Var}}[\bar{x}] \right) \, .
	\label{eq:dist_mean_multinomial}
\end{equation}

\subsubsection{Distribution of sample variance}
Next, we consider the bootstrap distribution of the sample variance. 
Similar to the sample mean, we express it in terms of its multiplicity as 
\begin{equation}
	s_B^2 = \frac{1}{N} \sum_{i=1}^N w_i \left( x_i - \bar{x}_B \right)^2
		= \frac{1}{N} \sum_{i=1}^N w_i x_i^2 - \bar{x}_B^{\,2} \, ,
	\label{eq:var_multinomial}
\end{equation}
where the second equality follows from $\sum_i w_i = N$. 
The first moment can be calculated by taking expectation and
inserting Eq.~\eqref{eq:var_mean_multinomial},
\begin{equation}
	\begin{aligned}
		\EX[s_B^2] &= \frac{1}{N} \sum_{i=1}^N x_i^2 - \mathrm{Var}[\bar{x}_B] - \bar{x}^2 \\
			&= \frac{N-1}{N} s^2 - \frac{N-1}{N^2} s^2
			= \frac{(N-1)^2}{N^2} s^2 \, ,
		\label{eq:exp_var_multinomial}
	\end{aligned}
\end{equation}
where in the first line we have used the relation between the 
expected value of the product of two random variables and their covariance.

The calculation of the second moment is more involved. 
We start by rewriting \cref{eq:var_multinomial} in a form that makes direct connection to the
central moments.
\begin{equation}
	s_B^2 = \underbrace{\left(\frac{1}{N} \sum_{i=1}^{N} w_i (x_i - \bar{x})^2\right)}_{V}
		- \underbrace{\left(\frac{1}{N} \sum_{i=1}^{N} w_i (x_i - \bar{x})\right)^2}_{U^2}
\end{equation}
The variance is then given by
\begin{equation}
	\begin{aligned}
		\mathrm{Var}[s_B^2] &= \mathrm{Var}[V - U^2] \\
			&= \mathrm{Var}[V] + \mathrm{Var}[U^2] - 2 \, \mathrm{Cov}[V, U^2] \, , \\
	\end{aligned}
\end{equation}
where each term can be simplified individually. 
The first term is
\begin{widetext}
	\begin{equation}
		\begin{aligned}
			\mathrm{Var}[V] 
				&= \underbrace{\left[\frac{1}{N^2} \sum_{i,j}^{N} \EX[w_i w_j] (x_i - \bar{x})^2 (x_j - \bar{x})^2\right]}_{\EX[V^2]} - 
					\underbrace{\left[\frac{1}{N} \sum_{i=1}^{N} \EX[w_i] (x_i - \bar{x})^2\right]^2}_{\EX[V]^2} \\
				&= \frac{1}{N^2} \left[\sum_{i=1}^{N} \EX[w_i^2] (x_i - \bar{x})^4 + \sum_{i \neq j}^{N} \EX[w_i w_j] (x_i - \bar{x})^2 (x_j - \bar{x})^2 \right]
					- \left[\frac{1}{N} \sum_{i=1}^{N} \EX[w_i] (x_i - \bar{x})^2\right]^2 \\
				&= \frac{1}{N^2} \left[\left(\frac{N^{\underline{2}}}{N^2} + \frac{N^{\underline{1}}}{N}\right) \sum_{i=1}^{N} (x_i - \bar{x})^4
					+ \frac{N^{\underline{2}}}{N^2} \sum_{i \neq j}^{N} (x_i - \bar{x})^2 (x_j - \bar{x})^2\right] 
					- \left[\frac{1}{N} \sum_{i=1}^{N} (x_i - \bar{x})^2\right]^2 \\
				&= \frac{1}{N^2} \left[\frac{N^{\underline{2}}}{N^2} \left(\sum_{i=1}^{N} (x_i - \bar{x})^2\right)^2 
					+ \frac{N^{\underline{1}}}{N} \sum_{i=1}^{N} (x_i - \bar{x})^4\right] 
					- \left[\frac{1}{N} \sum_{i=1}^{N} (x_i - \bar{x})^2\right]^2 
				= -\frac{1}{N} \mu_2^2 + \frac{1}{N} \mu_4 \, ,
		\end{aligned}
	\end{equation}
\end{widetext}
where, 
in the last line, we have grouped terms by their falling factorial powers,
and expressed the result in terms of the central moments.

The second term is $\mathrm{Var}[U^2] = \EX[U^4] - \EX[U^2]^2$, where
\begin{equation}
	\begin{aligned}
		\EX[U^2] &= \frac{1}{N^2} \sum_{i,j}^{N} \EX[w_i w_j] (x_i - \bar{x}) (x_j - \bar{x}) \\
			&= \frac{1}{N^2} \sum_{i=1}^{N} (x_i - \bar{x})^2 = \frac{1}{N} \mu_2 \, , \\
	\end{aligned}
\end{equation}
and, 
\begin{widetext}
	\begin{equation}
		\begin{aligned}
			\EX[U^4] &= \frac{1}{N^4} \sum_{i,j,k,l}^{N} \EX[w_i w_j w_k w_l] (x_i - \bar{x}) (x_j - \bar{x}) (x_k - \bar{x}) (x_l - \bar{x}) \\
				&= \frac{1}{N^4} \left[ 
						\sum_{i=1}^{N} \EX[w_i^4] (x_i - \bar{x})^4 
						+ 4 \sum_{i \neq j}^{N} \EX[w_i^3 w_j] (x_i - \bar{x})^3 (x_j - \bar{x})
						+ 3 \sum_{i \neq j}^{N} \EX[w_i^2 w_j^2] (x_i - \bar{x})^2 (x_j - \bar{x})^2 \right. \\
						&\left. \hspace{8mm} + 6 \sum_{all \, distinct}^{N} \EX[w_i^2 w_j w_k] (x_i - \bar{x})^2 (x_j - \bar{x}) (x_k - \bar{x})
						+ \sum_{all \, distinct}^{N} \EX[w_i w_j w_k w_l] (x_i - \bar{x}) (x_j - \bar{x}) (x_k - \bar{x}) (x_l - \bar{x})
					\right] \\
				&= \frac{1}{N^4} \left[ 
						\left(\frac{N^{\underline{4}}}{N^4} + 6\frac{N^{\underline{3}}}{N^3} + 7\frac{N^{\underline{2}}}{N^2} + \frac{N^{\underline{1}}}{N}\right) \sum_{i=1}^{N} (x_i - \bar{x})^4 
						+ 4 \left(\frac{N^{\underline{4}}}{N^4} + 3\frac{N^{\underline{3}}}{N^3} + \frac{N^{\underline{2}}}{N^2}\right) \sum_{i \neq j}^{N} (x_i - \bar{x})^3 (x_j - \bar{x}) \right. \\
						&\left. \hspace{8mm} + 3 \left(\frac{N^{\underline{4}}}{N^4} + 2\frac{N^{\underline{3}}}{N^3} + \frac{N^{\underline{2}}}{N^2}\right) \sum_{i \neq j}^{N} (x_i - \bar{x})^2 (x_j - \bar{x})^2 
						+ 6 \left(\frac{N^{\underline{4}}}{N^4} + \frac{N^{\underline{3}}}{N^3}\right) \sum_{all \, distinct}^{N} (x_i - \bar{x})^2 (x_j - \bar{x}) (x_k - \bar{x}) \right. \\
						&\left. \hspace{8mm} + \left(\frac{N^{\underline{4}}}{N^4}\right) \sum_{all \, distinct}^{N} (x_i - \bar{x}) (x_j - \bar{x}) (x_k - \bar{x}) (x_l - \bar{x})
					\right] \\
				&= \frac{1}{N^4} \left[
						\frac{N^{\underline{4}}}{N^4} \left(\sum_{i=1}^{N} (x_i - \bar{x})\right)^4
						+ \frac{N^{\underline{3}}}{N^3} \left(\sum_{i=1}^{N} (x_i - \bar{x})\right)^2 \sum_{j=1}^{N} (x_j - \bar{x})^2 
						+ \frac{N^{\underline{1}}}{N} \sum_{i=1}^{N} (x_i - \bar{x})^4 \right. \\
						&\left. \hspace{8mm} + \frac{N^{\underline{2}}}{N^2} \left\{3 \left(\sum_{i=1}^{N} (x_i - \bar{x})^2\right)^2 + 4 \sum_{i=1}^{N} (x_i - \bar{x})^3 \sum_{j=1}^{N} (x_j - \bar{x})\right\}
					\right] 
				= \frac{3N(N-1)}{N^4} \mu_2^2 + \frac{1}{N^3} \mu_4 \, . \\
		\end{aligned}
	\end{equation}
\end{widetext}
Therefore, 
\begin{equation}
	\mathrm{Var}[U^2] = \frac{2N - 3}{N^3} \mu_2^2 + \frac{1}{N^3} \mu_4
\end{equation}

The third term is 
\begin{equation}
	\begin{aligned}
		\mathrm{Cov}[V, U^2] &= \EX[V U^2] - \EX[V] \EX[U^2] \\
				&= \frac{1}{N^2} (\mu_4 - \mu_2^2) \\
	\end{aligned}
\end{equation}

Putting all the pieces together, 
the second moment of the sample variance is given by
\begin{align}
	\mathrm{Var}[s_B^2] &= \frac{(N-1)^2}{N^3} \mu_4 - \frac{(N-1)(N-3)}{N^3} \mu_2^2 \\
		&= \frac{2(N-1)}{N^2} \mu_2^2 \, ,
	\label{eq:var_var_multinomial}
\end{align}
where the second line specializes to a normal population, for which
$\mu_4 = 3 \mu_2^2$, and retains only the leading behavior in $1/N$.
We stop here without trying to establish the asymptotic shape of this distribution.

\subsection{Poisson case}
\label{subsec:example_poisson}
We derive the analogous expressions for the Poisson bootstrap.
The important difference is that the size of the resampled dataset varies.
We therefore condition on the realized size $N' = \sum_i w_i \sim \mathrm{Poisson}(N)$ 
and average over it afterward.

For a fixed $N' = n$ the weights are $\mathrm{Multinomial}(n, \{1/N\}_{i=1}^N)$ (\cref{eq:conditioning}), so
$\EX[w_i | n] = n/N$, $\mathrm{Var}[w_i | n] = (n/N)(1 - 1/N)$, and
$\mathrm{Cov}[w_i, w_j | n] = -n/N^2$. 
Every multinomial result above thus carries over term by term. 

\subsubsection{Distribution of the sample mean}
The Poisson bootstrap mean is
\begin{equation}
	\bar{x}_P = \frac{1}{N'} \sum_{i=1}^{N} w_i x_i \, ,
	\qquad
	w_i \sim \mathrm{Poisson}(1) \,,
	\label{eq:mean_poisson}
\end{equation}
where $N' = \sum w_i$. 
Since the estimator is undefined for $N'=0$, we condition on $N'>0$ in the derivations below.
The probability of an empty realization, $P(N'=0)=e^{-N}$, is exponentially suppressed with $N$ and is, therefore, negligible beyond a few tens of observations.
For the general case, see \cref{app:poisson}.
 
Since $\EX[\bar{x}_P | N' = n] = n^{-1} \sum_i (n/N) x_i = \bar{x}$ for any $n$,
we have $\EX[\bar{x}_P] = \bar{x}$.
Hence, the Poisson bootstrap centers on the sample mean as well, 
just like the multinomial case.

The second moment of the bootstrap mean can be expressed as
\begin{equation}
	\mathrm{Var}[\bar{x}_P] = \underbrace{\mathrm{Var}\!\left[\EX[\bar{x}_P | N']\right]}_{= \, 0} + \, \EX\!\left[\mathrm{Var}[\bar{x}_P | N']\right] \, .
	\label{eq:total_variance}
\end{equation}
where the first term cancels because $\EX[\bar{x}_P | N']$ is a constant as shown above. 
The surviving term is given by,
\begin{equation}
	\begin{aligned}
		\mathrm{Var}[\bar{x}_P | N' = n] &= \frac{1}{n^2} \left[ \frac{n}{N}\left(1 - \frac{1}{N}\right) \sum_{i=1}^N x_i^2 - \frac{n}{N^2} \sum_{i \neq j}^N x_i x_j \right] \\
			&= \frac{N-1}{n} \widehat{\mathrm{Var}}[\bar{x}] \, ,
		\label{eq:cond_var_poisson}
	\end{aligned}
\end{equation}
which is \cref{eq:var_mean_multinomial} rescaled by $N/n$. Averaging over
$n$ requires $\EX[1/n]$, which for a Poisson variate of mean $N$ admits the
asymptotic expansion
\begin{equation}
	\EX\!\left[\frac{1}{N'}\,\middle|\,N'>0\right] = \frac{1}{N} + \frac{1}{N^2} + \mathcal{O}\!\left(N^{-3}\right)
	\qquad (N \to \infty) \, ,
	\label{eq:inverse_poisson}
\end{equation}
so that
\begin{equation}
	\mathrm{Var}[\bar{x}_P] = \left(1 + \frac{1}{N}\right) \frac{N-1}{N} \widehat{\mathrm{Var}}[\bar{x}] + \mathcal{O}\!\left(N^{-2}\right) \, ,
	\label{eq:var_mean_poisson}
\end{equation}
and
\begin{equation}
	\bar{x}_P \sim \mathcal{N}\!\left(\bar{x}_P \,\middle|\, \bar{x}, \, \left(1 + \frac{1}{N}\right) \frac{N-1}{N} \widehat{\mathrm{Var}}[\bar{x}] \right) \, .
	\label{eq:dist_mean_poisson}
\end{equation}
The two bootstrap distributions share the same center and differ only in width.
The fluctuating dataset size inflates the Poisson bootstrap variance by a factor
$1 + 1/N$, which is the $1/\sqrt{N}$ fractional spread of \cref{subsec:poisson}
entering at second order. 
Notably, this factor cancels the $(N-1)/N$ deficit of the multinomial bootstrap, 
recovering $\widehat{\mathrm{Var}}[\bar{x}]$ with no error at first order in $1/N$, 
whereas the multinomial bootstrap underestimates it at that order. 

We remark that without conditioning on $N' > 0$, $\EX[1/N']$ diverges because of the finite probability of $N'=0$. 
However, this does not make $\mathrm{Var}[\bar{x}_P]$ infinite since \cref{eq:cond_var_poisson} was derived for a realization containing at least one event. 
The conditioning adopted here excludes empty realizations and introduces no ambiguity in the definition of the estimator.
When $N'=0$, every weight is zero because the realization contains no data, and $\bar x_P$ cannot fluctuate, so its variance is zero rather than infinite.
Such realizations can be discarded and change the results above only at $\mathcal{O}(e^{-N})$, as we show in Appendix~\ref{app:poisson}.

\subsubsection{Distribution of the sample variance}
The bootstrap sample variance follows the same route. 
Writing
\begin{equation}
	s_P^2 = \frac{1}{N'} \sum_{i=1}^N w_i \left( x_i - \bar{x}_P \right)^2
		= \frac{1}{N'} \sum_{i=1}^N w_i x_i^2 - \bar{x}_P^{\,2} \, ,
	\label{eq:var_poisson}
\end{equation}
and conditioning as before, the first term averages to $N^{-1} \sum_i x_i^2$
while the second follows from Eq.~\eqref{eq:cond_var_poisson}, so that
\begin{equation}
	\begin{aligned}
		\EX[s_P^2 | N' = n] &= \frac{1}{N} \sum_{i=1}^N x_i^2 - \bar{x}^2 - \frac{N-1}{n} \widehat{\mathrm{Var}}[\bar{x}] \\
			&= \frac{N-1}{N} \left( 1 - \frac{1}{n} \right) s^2 \, ,
		\label{eq:cond_exp_var_poisson}
	\end{aligned}
\end{equation}
where we have used $\mu_2 = (N-1) s^2 / N$. 
Setting $n = N$ recovers \cref{eq:exp_var_multinomial}, as it must. 
Averaging over $N'$ with \cref{eq:inverse_poisson},
\begin{equation}
	\begin{aligned}
		\EX[s_P^2] &= \frac{N-1}{N} \left( 1 - \frac{1}{N} - \frac{1}{N^2} \right) s^2 + \mathcal{O}\!\left(N^{-3}\right) \\
			&= \EX[s_B^2] - \frac{s^2}{N^2} + \mathcal{O}\!\left(N^{-3}\right) \, ,
		\label{eq:exp_var_poisson}
	\end{aligned}
\end{equation}
so the estimates of the sample variance is identical at first order in $1/N$.

The second moment can be decomposed into conditional expressions as
\begin{equation}
	\mathrm{Var}[s_P^2] = \mathrm{Var}[\EX[s_P^2 | N']] + \EX[\mathrm{Var}[s_P^2 | N']]
\end{equation}
Both terms of the law of total variance now contribute, because
Eq.~\eqref{eq:cond_exp_var_poisson} depends on $n$. 
The first is nonetheless negligible since 
$\mathrm{Var}[1/N'] = N^{-3} + \mathcal{O}(N^{-4})$ for a Poisson variate of mean $N$, making
\begin{equation}
	\begin{aligned}
		\mathrm{Var}\!\left[\EX[s_P^2 | N']\right] &= \left(\frac{N-1}{N} s^2\right)^{\!2} \mathrm{Var}\!\left[\frac{1}{N'}\right] \\
			&= \frac{s^4}{N^3} + \mathcal{O}\!\left(N^{-4}\right) \, ,
	\label{eq:first_term_var_poisson}
	\end{aligned}
\end{equation}
two orders smaller than the leading behavior. 

The second term follows from the same representation.
At fixed $N' = n$, the resample consists of $n$ independent draws, 
so \cref{eq:var_var_multinomial} applies with the resample
size $N$ replaced by $n$ and the moments $\mu_p$ unchanged,
\begin{equation}
	\mathrm{Var}[s_P^2 | N' = n] = \frac{(n-1)^2}{n^3} \mu_4 - \frac{(n-1)(n-3)}{n^3} \mu_2^2 \, .
	\label{eq:cond_var_var_poisson}
\end{equation}
Expanding in powers of $1/n$ and averaging, we obtain
\begin{equation}
	\begin{aligned}
		\mathrm{Var}[s_P^2] &= \frac{\mu_4 - \mu_2^2}{N} + \frac{3 \mu_2^2 - \mu_4}{N^2} + \mathcal{O}\!\left(N^{-3}\right) \\
			&= \left( 1 + \frac{1}{N} \right) \mathrm{Var}[s_B^2] + \mathcal{O}\!\left(N^{-3}\right) \, .
		\label{eq:var_var_poisson}
	\end{aligned}
\end{equation}
The factor $1 + 1/N$ of Eq.~\eqref{eq:var_mean_poisson} thus reappears. 
The variable dataset size inflates the width of the Poisson
bootstrap distribution by the same amount for the sample variance as for the
sample mean, and the two methods converge as $N$ grows.

\begin{figure}
	\centering
	\includegraphics[width=\columnwidth]{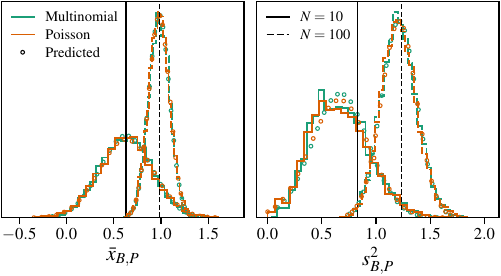}
	\caption{Bootstrap distributions of the sample mean $\bar{x}_{B,P}$ (left) and the sample variance $s^2_{B,P}$ (right) for a fixed observed sample size of $N=10$ (solid) and $N=100$ (dashed), drawn from a normal distribution with unit mean and variance.
	The histograms show $10^4$ realizations from the multinomial (green) and Poisson (orange) bootstrap distributions, while open circles show Gaussians with the mean and variance predicted by \cref{eq:dist_mean_multinomial,eq:exp_var_multinomial,eq:var_var_multinomial} for the multinomial bootstrap and by \cref{eq:dist_mean_poisson,eq:exp_var_poisson,eq:var_var_poisson} for the Poisson bootstrap.
	Vertical black lines mark the mean $\bar{x}$ and the unbiased variance $s^2$ of the observed sample.
	For $s^2_{B,P}$ the Gaussian matches only the predicted moments: at small $N$ the true distribution is skewed and bounded below by zero, and its offset below $s^2$ is the bias of \cref{eq:exp_var_multinomial,eq:exp_var_poisson}.}
	\label{fig:simple_example}
\end{figure}

In \cref{fig:simple_example}, we verify these results by direct simulation. 
We draw samples of size $N=10$ and $N=100$ from a normal distribution with unit mean and unit variance.
We keep the sample fixed and generate $10^4$ bootstrap realizations using each method, evaluating $\bar{x}_{B,P}$ and $s^2_{B,P}$ for each realization.
We also compute the means and variances of the original samples.
As expected, the bootstrap distributions of the sample mean are both centered on $\bar{x}$.
In contrast, the bootstrap distributions of the sample variance are centered below the observed value $s^2$.
This is because the bootstrap distribution of the sample variance is skewed and only approaches a Gaussian distribution as $N$ increases, as evidenced by the $N=100$ case.

\section{GW example}
\label{sec:gw_example}
We now apply both bootstrap methods to standard tests of \ac{GR} performed on a catalog of \ac{GW}
events. 
Each event carries a beyond-\ac{GR} parameter $x_i$ assumed to be drawn from a
population $p(x | \bm{\lambda}) = \mathcal{N}(x | \mu, \sigma^2)$, 
so that $\bm{\lambda} = (\mu, \sigma^2)$ and \ac{GR} corresponds to
$\mu = \sigma^2 = 0$. 
We neglect selection effects throughout, setting $\xi(\bm{\lambda}) = 1$, as is standard in hierarchical tests of \ac{GR}~\cite{Isi:2019asy,LIGOScientific:2026wpt,LIGOScientific:2026oim}. 
The impact of selection effects on such tests has been studied in \textcite{Magee:2023muf}.
We take the single-event likelihood to be Gaussian in $x$, 
\begin{equation}
	p(d_i | x) \propto \mathcal{N}\!\left(x \,\middle|\, \mu_{\mathrm{obs},i}, \sigma_{\mathrm{obs},i}^2\right) \, ,
	\label{eq:gw_single_event}
\end{equation}
where $\mu_{\mathrm{obs},i}$ and $\sigma_{\mathrm{obs},i}^2$ are the mean and
variance measured for event $i$. 
We assign every event a common width, $\sigma_{\mathrm{obs},i} = \sigma_{\mathrm{obs}}$, 
to keep the problem analytically tractable.

We note that \cref{eq:gw_single_event} and the population model $p(x|\boldsymbol\lambda)$ are both Gaussian in $x$, but they describe different things. 
The population model is a probability distribution over the true values of $x$ across events, and its width $\sigma$ represents the population's intrinsic spread. 
The likelihood instead is a function of $x$ at fixed data and describes how well each value of $x$ fits the data of event $i$, and its width $\sigma_{{\rm obs},i}$ is set by the detector noise. 

The sample mean and variance of the measured means are
\begin{equation}
	\begin{aligned}
	\mathrm{mean}(\mu_{\mathrm{obs}}) &= \frac{1}{N} \sum_{i=1}^N \mu_{\mathrm{obs},i} \, , \\
	\mathrm{var}(\mu_{\mathrm{obs}}) &= \frac{1}{N} \sum_{i=1}^N \left( \mu_{\mathrm{obs},i} - \mathrm{mean}(\mu_{\mathrm{obs}}) \right)^2 \, .
	\label{eq:gw_estimators}
	\end{aligned}
\end{equation}
For $N \gg 1$ the population
posterior factorizes~\cite{Isi:2022cii,Pacilio:2023uef,Dhani:2025xgt},
\begin{equation}
	p(\mu, \sigma^2 | \bm{d}) \approx p(\mu | \bm{d}) \, p(\sigma^2 | \bm{d}) \, ,
	\label{eq:gw_factorization}
\end{equation}
with the two factors given by
\begin{equation}
	\begin{aligned}
		p(\mu | \bm{d}) &\approx \mathcal{N}\!\left(\mu \,\middle|\, \mathrm{mean}(\mu_{\mathrm{obs}}), \, \frac{\mathrm{var}(\mu_{\mathrm{obs}})}{N}\right) \, , \\
		p(\sigma^2 | \bm{d}) &\approx \mathcal{N}\!\left(\sigma^2 \,\middle|\, \mathrm{var}(\mu_{\mathrm{obs}}) - \sigma_{\mathrm{obs}}^2, \, \frac{2 \, \mathrm{var}(\mu_{\mathrm{obs}})^2}{N}\right) \, .
		\label{eq:gw_posteriors}
	\end{aligned}
\end{equation}

The measured means are themselves independent draws from the population
convolved with the measurement uncertainty,
\begin{equation}
	\mu_{\mathrm{obs},i} \sim \mathcal{N}\!\left(\mu_{\mathrm{obs},i} \,\middle|\, \mu_{\mathrm{true}}, \, \Sigma^2 \right) \, ,
	\label{eq:gw_mu_obs}
\end{equation}
where $\mu_{\mathrm{true}}$ and $\sigma_{\mathrm{true}}^2$ define the true population 
and we write $\Sigma^2 \equiv \sigma_{\mathrm{true}}^2 + \sigma_{\mathrm{obs}}^2$
for the total variance of a single measurement. 
For a given catalog, Eq.~\eqref{eq:gw_estimators} therefore returns
two point estimates. 
Repeated catalogs drawn from the same population would
scatter them as
\begin{equation}
	\begin{aligned}
		\mathrm{mean}(\mu_{\mathrm{obs}}) &\sim \mathcal{N}\!\left(\mathrm{mean}(\mu_{\mathrm{obs}}) \,\middle|\, \mu_{\mathrm{true}}, \, \frac{\Sigma^2}{N}\right) \, , \\
		\mathrm{var}(\mu_{\mathrm{obs}}) &\sim \mathcal{N}\!\left(\mathrm{var}(\mu_{\mathrm{obs}}) \,\middle|\, \Sigma^2, \, \frac{2 \Sigma^4}{N}\right) \, .
		\label{eq:true_sampling_distr_gw}
	\end{aligned}
\end{equation}
Since we cannot repeat our measurements, we bootstrap the single catalog we
actually hold, and in the following, we will derive the corresponding expressions for those estimators.

\subsection{Multinomial case}
The results of \cref{sec:example} carries over under the substitutions
$x_i \to \mu_{\mathrm{obs},i}$, $\bar{x} \to \mathrm{mean}(\mu_{\mathrm{obs}})$,
and $\mu_2 \to \mathrm{var}(\mu_{\mathrm{obs}})$. 
As there, we hold the measured $\mu_{\mathrm{obs},i}$ fixed 
and let the weights vary across resamplings.

Note that this is in contrast to \cref{eq:true_sampling_distr_gw}, 
where each catalog is a fresh draw from the population. 
For the mean,
\begin{equation}
	\mathrm{mean}(\mu_{\mathrm{obs}})_B = \frac{1}{N} \sum_{i=1}^N w_i \mu_{\mathrm{obs},i} \, ,
	\label{eq:gw_mean_multinomial}
\end{equation}
we find
\begin{equation}
	\begin{aligned}
	\EX\!\left[\mathrm{mean}(\mu_{\mathrm{obs}})_B\right] &= \mathrm{mean}(\mu_{\mathrm{obs}}) \, , \\
	\mathrm{Var}\!\left[\mathrm{mean}(\mu_{\mathrm{obs}})_B\right] &= \frac{\mathrm{var}(\mu_{\mathrm{obs}})}{N} \, ,
	\label{eq:gw_mean_moments_multinomial}
	\end{aligned}
\end{equation}
the second of these exactly, since $s^2 = N \, \mathrm{var}(\mu_{\mathrm{obs}}) / (N-1)$
and hence $\widehat{\mathrm{Var}}[\bar{x}] = \mathrm{var}(\mu_{\mathrm{obs}}) / (N-1)$
in the present notation. 
The bootstrap distribution of the mean is therefore
\begin{equation}
	\mathrm{mean}(\mu_{\mathrm{obs}})_B \sim \mathcal{N}\!\left(\mathrm{mean}(\mu_{\mathrm{obs}})_B \,\middle|\, \mathrm{mean}(\mu_{\mathrm{obs}}), \, \frac{\mathrm{var}(\mu_{\mathrm{obs}})}{N}\right) \, .
	\label{eq:gw_dist_mean_multinomial}
\end{equation}

Comparing with \cref{eq:true_sampling_distr_gw} exposes the central feature
of the method. 
The bootstrap distribution has the correct width, because
$\EX[\mathrm{var}(\mu_{\mathrm{obs}})] = (N-1) \Sigma^2 / N$ recovers $\Sigma^2$
up to $\mathcal{O}(1/N)$, but it is centered on the observed
$\mathrm{mean}(\mu_{\mathrm{obs}})$ rather than on $\mu_{\mathrm{true}}$. The
displacement is the estimation error
$\mathrm{mean}(\mu_{\mathrm{obs}}) - \mu_{\mathrm{true}}$, itself a random offset
of order $\Sigma / \sqrt{N}$. 
This is a feature of bootstrap methods because
any distribution we construct from a single observed catalog will inherit that
catalog's peculiarities.

The sample variance behaves the same way. 
Writing
\begin{equation}
	\mathrm{var}(\mu_{\mathrm{obs}})_B = \frac{1}{N} \sum_{i=1}^N w_i \left( \mu_{\mathrm{obs},i} - \mathrm{mean}(\mu_{\mathrm{obs}})_B \right)^2 \, ,
	\label{eq:gw_var_multinomial}
\end{equation}
the results of Sec.~\ref{sec:example} give
\begin{equation}
	\begin{aligned}
		\EX\!\left[\mathrm{var}(\mu_{\mathrm{obs}})_B\right] &= \frac{N-1}{N} \, \mathrm{var}(\mu_{\mathrm{obs}}) \, , \\
		\mathrm{Var}\!\left[\mathrm{var}(\mu_{\mathrm{obs}})_B\right] &= \frac{(N-1)^2}{N^3} \mu_4 - \frac{(N-1)(N-3)}{N^3} \mathrm{var}(\mu_{\mathrm{obs}})^2 \\
			&= \frac{2(N-1)}{N^2} \mathrm{var}(\mu_{\mathrm{obs}})^2 \, ,
		\label{eq:gw_var_moments_multinomial}
	\end{aligned}
\end{equation}
where the second line follows exactly on setting $\mu_4 = 3 \, \mathrm{var}(\mu_{\mathrm{obs}})^2$.
Unlike in \cref{sec:example}, this relation needs no extra assumption here since
the $\mu_{\mathrm{obs},i}$ are Gaussian by construction (\cref{eq:gw_mu_obs}), 
and for large $N$ their fourth central moment satisfies $\mu_4 \to 3 \Sigma^4$, 
while $\mathrm{var}(\mu_{\mathrm{obs}}) \to \Sigma^2$. 
Both moments again match \cref{eq:true_sampling_distr_gw} up to corrections of order $1/N$.

\subsection{Poisson case}
Similar to the multinomial case, the results of \cref{sec:example} carry over.
The bootstrap mean and variance are obtained by
assigning independent $\mathrm{Poisson}(1)$ weights and normalizing by the
realized catalog size $N' = \sum_i w_i$ 
and is given by
\begin{equation}
	\begin{aligned}
		\mathrm{mean}(\mu_{\mathrm{obs}})_P &= \frac{1}{N'} \sum_{i=1}^N w_i \mu_{\mathrm{obs},i} \, , \\
		\mathrm{var}(\mu_{\mathrm{obs}})_P &= \frac{1}{N'} \sum_{i=1}^N w_i \left( \mu_{\mathrm{obs},i} - \mathrm{mean}(\mu_{\mathrm{obs}})_P \right)^2 \, .
		\label{eq:gw_poisson_estimators}
	\end{aligned}
\end{equation}
The conditioning argument of Sec.~\ref{sec:example} applies verbatim, 
so the expectation value and variance of $\mathrm{mean}(\mu_{\mathrm{obs}})_P$ takes the forms
\begin{equation}
	\begin{aligned}
		\EX\!\left[\mathrm{mean}(\mu_{\mathrm{obs}})_P\right] &= \mathrm{mean}(\mu_{\mathrm{obs}}) \, , \\
		\mathrm{Var}\!\left[\mathrm{mean}(\mu_{\mathrm{obs}})_P\right] &= \left(1 + \frac{1}{N}\right) \frac{\mathrm{var}(\mu_{\mathrm{obs}})}{N} + \mathcal{O}\!\left(N^{-3}\right) \, , \\
		\label{eq:gw_poisson_mean}
	\end{aligned}
\end{equation}
and the corresponding expressions for $\mathrm{var}(\mu_{\mathrm{obs}})_P$ are
\begin{equation}
	\begin{aligned}
		\EX\!\left[\mathrm{var}(\mu_{\mathrm{obs}})_P\right] &= \frac{N-1}{N} \left(1 - \frac{1}{N}\right) \mathrm{var}(\mu_{\mathrm{obs}}) + \mathcal{O}\!\left(N^{-2}\right) \, , \\
		\mathrm{Var}\!\left[\mathrm{var}(\mu_{\mathrm{obs}})_P\right] &= \left(1 + \frac{1}{N}\right) \mathrm{Var}\!\left[\mathrm{var}(\mu_{\mathrm{obs}})_B\right] + \mathcal{O}\!\left(N^{-3}\right) \, .
		\label{eq:gw_poisson_var}
	\end{aligned}
\end{equation}
The Poisson bootstrap therefore tracks the multinomial bootstrap on this problem
to first order in $1/N$, and reproduces Eq.~\eqref{eq:true_sampling_distr_gw} to
the same accuracy.

\section{Bootstrapping the quantiles}
\label{sec:quantiles}
In the previous section, we derived the bootstrap distributions for the mean and variance of the
observed sample. 
However, this is typically not the quantity of interest in GW astronomy. 
A convenient scalar summary of the \ac{GR} test is the credible level at which
the \ac{GR} point $(\mu, \sigma^2) = (0,0)$ sits in the population posterior,
i.e., the posterior mass enclosed by the isoprobability contour passing
through it,
\begin{equation}
	\begin{aligned}
		Q_0 &= \int_{p > p(0,0)} p(\mu, \sigma^2 | \bm{d}) \, d\mu \, d\sigma^2 \\
			&\approx \int_{p > p(0,0)} p(\mu | \bm{d}) \, p(\sigma^2 | \bm{d}) \, d\mu \, d\sigma^2 \, ,
		\label{eq:quantile_def}
	\end{aligned}
\end{equation}
where the second form invokes the factorization of
\cref{eq:gw_factorization}. 
If the value of $Q_0$ is close to unity, it places \ac{GR} in the tail of the posterior.

We rewrite the two marginal distributions of Eq.~\eqref{eq:gw_posteriors} in compactified form as
$\mathcal{N}(\mu | m_1, s_1^2)$ and $\mathcal{N}(\sigma^2 | m_2, s_2^2)$, such that
\begin{equation}
	\begin{aligned}
		m_1 &= \mathrm{mean}(\mu_{\mathrm{obs}}) \, , &
		s_1^2 &= \frac{\mathrm{var}(\mu_{\mathrm{obs}})}{N} \, , \\
		m_2 &= \mathrm{var}(\mu_{\mathrm{obs}}) - \sigma_{\mathrm{obs}}^2 \, , &
		s_2^2 &= \frac{2 \, \mathrm{var}(\mu_{\mathrm{obs}})^2}{N} \, .
	\end{aligned}
	\label{eq:quantile_params}
\end{equation}
Since variance cannot be negative, 
the posterior has support only for $\sigma^2 > 0$ and 
hence, the normalization is $\mathcal{Z} = \Phi(m_2 / s_2)$, 
where $\Phi$ is the standard normal cumulative distribution. 
The truncation rescales the density by a constant and so leaves the
contour in \cref{eq:quantile_def} unchanged. 
It does, however, change the posterior mass enclosed by that contour, and hence the credible level assigned to the GR point. 
For a product of Gaussians, the contour is defined by the ellipse
\begin{equation}
	\frac{(\mu - m_1)^2}{s_1^2} + \frac{(\sigma^2 - m_2)^2}{s_2^2}
		= \frac{m_1^2}{s_1^2} + \frac{m_2^2}{s_2^2} \, ,
	\label{eq:quantile_ellipse}
\end{equation}
and the domain of integration is its interior intersected with the half-plane
$\sigma^2 > 0$.

\begin{figure}
	\centering
	\includegraphics[width=\columnwidth]{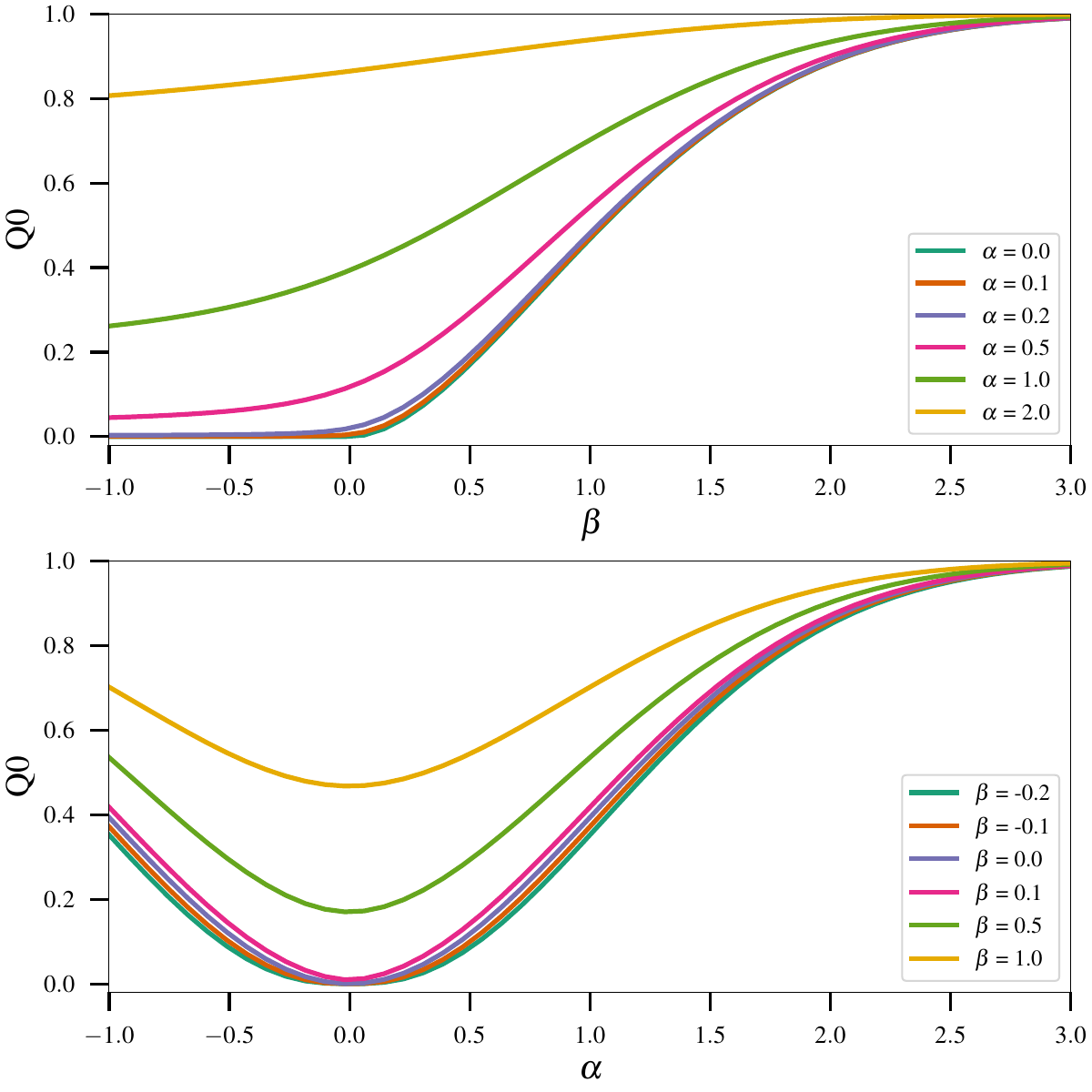}
	\caption{Variation of the quantile $Q_0$ with the Mahalonobis distance of the posterior mean 
		along each direction from the origin. The dependence of $Q_0$ on $\beta$ for fixed values of alpha
		and its dependence on $\alpha$ for fixed $\beta$ are shown in the top and bottom panels, 
		respectively. Note that $Q_0$ is symmetric relative to $\alpha$.}
	\label{fig:q0_function}
\end{figure}

Standardizing the two coordinates, $u = (\mu - m_1)/s_1$ and
$v = (\sigma^2 - m_2)/s_2$, the Jacobian cancels the Gaussian prefactors and
\begin{equation}
	\begin{aligned}
		Q_0 = \frac{1}{2 \pi \mathcal{Z}} &\int_{\mathcal{C}} du \, dv \, \exp\!\left[-\tfrac{1}{2}\left(u^2 + v^2\right)\right] \, , \\
		&\mathcal{C} = \left\{ u^2 + v^2 \leq R^2 \right\} \cap \left\{ v > -\beta \right\} \, ,
		\label{eq:quantile_standardized}
	\end{aligned}
\end{equation}
where we have introduced the standardized offsets
\begin{equation}
	\alpha \equiv \frac{m_1}{s_1} \, ,
	\qquad
	\beta \equiv \frac{m_2}{s_2} \, ,
	\qquad
	R^2 = \alpha^2 + \beta^2 \, ,
	\qquad
	\mathcal{Z} = \Phi(\beta) \, .
	\label{eq:quantile_offsets}
\end{equation}
In this new coordinate system, the geometry of the posterior distribution is as follows.
The posterior peaks at the origin, 
the \ac{GR} point lies at $(u, v) = (-\alpha, -\beta)$, a distance $R$ away, 
and the boundary $\sigma^2 = 0$ is the horizontal line defined by $v = -\beta$. 
Thus $\alpha$ and $\beta$ count the standard deviations separating \ac{GR} from the
posterior peak along each direction, and $R$ is their quadrature sum.

Introducing polar coordinates $u = r \cos\theta$ and $v = r \sin\theta$ reduces
\cref{eq:quantile_standardized} to
\begin{equation}
	\begin{aligned}
		Q_0 &= \frac{1}{2 \pi \mathcal{Z}} \int_0^R dr \, r \, e^{-r^2/2} A(r) \, , \\
		A(r) &= \int_{\sin\theta \, > \, -\beta/r} d\theta \, ,
		\label{eq:quantile_polar}
	\end{aligned}
\end{equation}
where $A(r)$ is the angular measure of the arc of radius $r$ that satisfies $\sigma^2 > 0$.
It requires care at small $r$. 
For $r > |\beta|$ the constraint excises a chord and $A(r) = \pi + 2 \arcsin(\beta / r)$, 
but for $r < |\beta|$ the circle lies entirely on one side of the line $v = -\beta$, 
and the constraint is either trivial or unsatisfiable depending on the sign of $\beta$. 
Collecting the three cases,
\begin{equation}
	A(r) = \begin{cases}
		2\pi \, , & r < |\beta| \ \text{ and } \ \beta > 0 \, , \\
		0 \, , & r < |\beta| \ \text{ and } \ \beta < 0 \, , \\
		\pi + 2 \arcsin\!\left(\beta / r\right) \, , & r > |\beta| \, ,
	\end{cases}
	\label{eq:angular_measure}
\end{equation}
which is continuous at $r = |\beta|$ and takes the compact form
$A(r) = \pi + 2 \arcsin\!\left[\max\left(-1, \min\left(1, \beta/r\right)\right)\right]$. 
Since $R \geq |\beta|$, with equality only
for $\alpha = 0$, the crossover always falls inside the integration range and
cannot be dropped.

The inner disk contributes analytically, giving
\begin{widetext}
	\begin{equation}
		Q_0 = \frac{1}{\Phi(\beta)} \left[ \Theta(\beta) \left( 1 - e^{-\beta^2/2} \right)
			+ \frac{1}{2} \int_{|\beta|}^{R} dr \, r \, e^{-r^2/2} \left( 1 + \frac{2}{\pi} \arcsin\frac{\beta}{r} \right) \right] \, ,
		\label{eq:quantile_final}
	\end{equation}
\end{widetext}
where $\Theta$ is the Heaviside step function. 
The integral in the second term admits no elementary closed form solution, 
and we evaluate it by quadrature. 
As a check, setting $\beta = 0$ removes the arcsine and returns 
$Q_0 = 1 - e^{-\alpha^2/2}$, the mass of a two-dimensional standard normal 
inside a disk of radius $|\alpha|$, as it must by symmetry.

\begin{figure}
	\centering
	\includegraphics[width=\columnwidth]{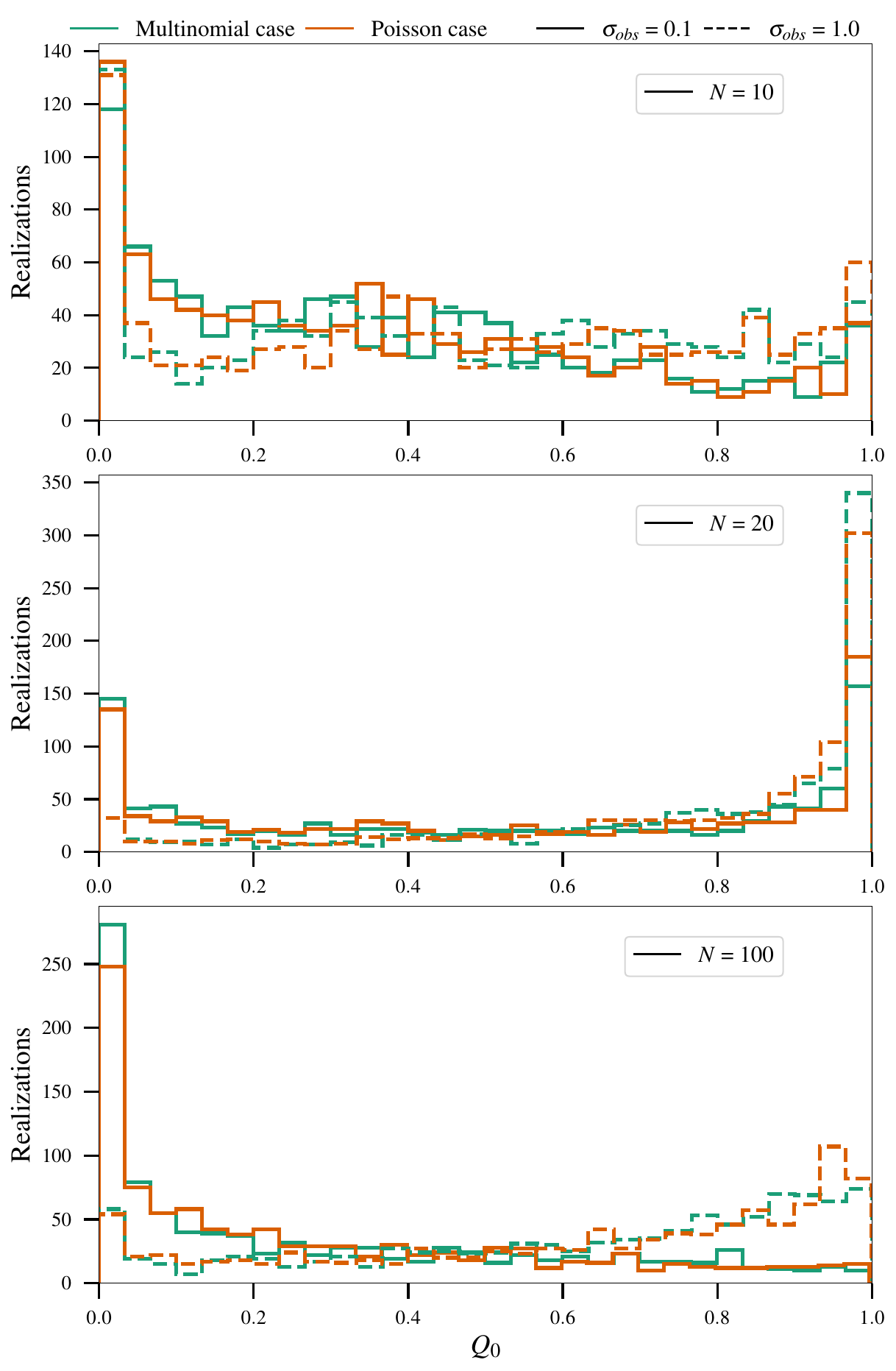}
	\caption{Distribution of $Q_0$ for simulated catalogs of sizes $N=10, 20, 100$, calculated using the 
		analytical formula \cref{eq:quantile_def}, assuming \ac{GR} is true, $\mu = \sigma = 0$. 
		The dashed and solid lines depict two cases of measurement uncertainties corresponding to $\sigma = 0.1, 1$.
		respectively.}
	\label{fig:q0_distribution}
\end{figure}

\begin{figure}
	\centering
	\includegraphics[width=\columnwidth]{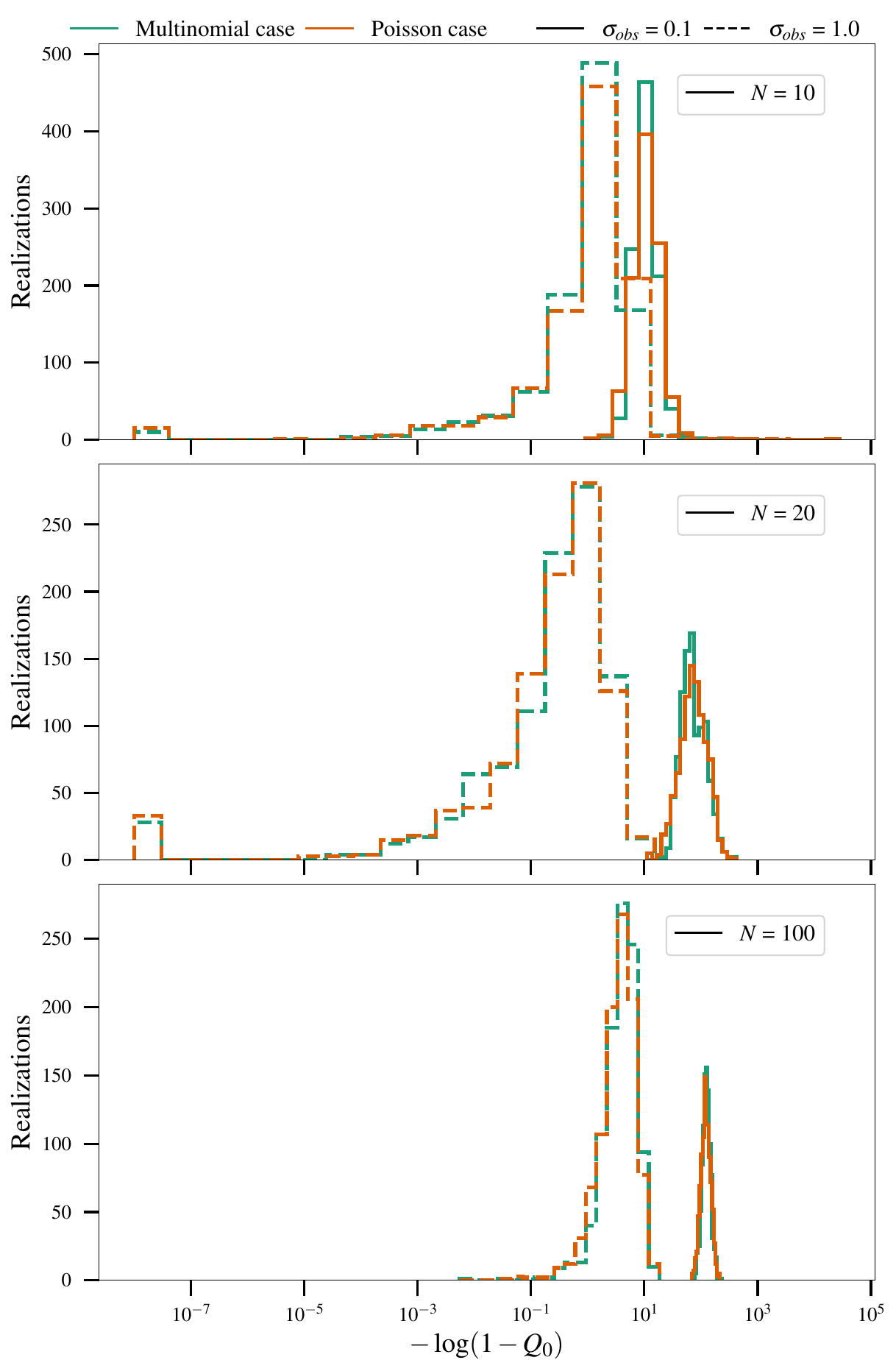}
	\caption{Distribution of $-\log(1 - Q_0)$ for simulated catalogs of sizes $N=10, 20, 100$, calculated using the 
		analytical formula \cref{eq:quantile_def}, for a non-\ac{GR} case with$\mu = 0.3$ and $\sigma = 0.2$. 
		The dashed and solid lines depict two cases of measurement uncertainties corresponding to $\sigma = 0.1, 1$.
		respectively. We compute the log-complement since $Q_0$ bunches up around $1$.}
	\label{fig:q0_distribution_ngr}
\end{figure}

\Cref{fig:q0_function} shows $Q_0$ as a function of $\alpha$ and $\beta$. 
Since $Q_0$ depends on $\alpha$ only through $\alpha^2$, it is symmetric under $\alpha\to-\alpha$, and increases monotonically with both $|\alpha|$ and $\beta$. 
For $\beta<0$, the marginal distribution for $\sigma^2$ peaks at negative values of $\sigma^2$.
As $\beta$ becomes more negative, the truncation retains an increasingly small fraction of the tail, causing $Q_0$ to decrease.
However, for $\alpha\neq0$, $Q_0$ approaches a finite, nonzero limit.
Thus, $Q_0$ vanishes only in the limit $\alpha\to0$ with $\beta\leq0$, when the GR point coincides with the maximum of the truncated posterior.

\Cref{eq:quantile_params,eq:quantile_final} show that
$Q_0$ depends on the catalog only through $\mathrm{mean}(\mu_{\mathrm{obs}})$ and
$\mathrm{var}(\mu_{\mathrm{obs}})$, whose bootstrap distributions we obtained in
\cref{sec:gw_example}. 
Bootstrapping the quantile therefore demands no new
machinery: for each realization we form
$\mathrm{mean}(\mu_{\mathrm{obs}})_B$ and $\mathrm{var}(\mu_{\mathrm{obs}})_B$,
map them through Eq.~\eqref{eq:quantile_params} to $\alpha$ and $\beta$, and
evaluate Eq.~\eqref{eq:quantile_final}. 
The ensemble of resulting values is the bootstrap distribution of $Q_0$. 
Because the map is nonlinear, that distribution
is not Gaussian even though its two arguments are asymptotically so, and we do
not attempt closed forms for its moments. 
Nothing in the construction is specific to the multinomial weights: 
replacing them by $\mathrm{Poisson}(1)$ weights
changes only how each realization is drawn, so the sequential updating of
\cref{subsec:poisson} carries through to the quantile unaltered. 
One choice does enter there, since a Poisson realization contains $N'$ rather than $N$ events:
\cref{eq:quantile_params} should use the realized size $N'$ in $s_1$ and
$s_2$, consistent with the self-normalized estimators of
\cref{sec:example}.

\Cref{fig:q0_distribution,fig:q0_distribution_ngr} show the distribution of $Q_0$ for a 
simulated \ac{GR} and non-\ac{GR} case. 
For \ac{GR}, the population is given by $\mu = \sigma^2 = 0$. 
We consider three sets of catalogs, corresponding to sizes $N = 10, 20, 100$. 
For each catalog, we take two values of the measurement errors, $\sigma_{\mathrm{obs}} = 0.1, 1.0$.
We compute the $Q_0$ distribution for both the bootstrap methods as described above. 
From \cref{fig:q0_distribution}, it can be observed that the two distributions are 
similar for all the cases, even when the catalog contains only $10$ events.
The other thing of note is that the $Q_0$ distribution can exclude \ac{GR} arbitrarily,
and since it lacks a frequentist coverage~\cite{Pacilio:2023uef}, one cannot make statements regarding 
the percentage of trials which will recover \ac{GR}.

For the non-\ac{GR} case, we take a population defined by $\mu = 0.3$ and $\sigma = 0.2$.
As before, we consider three sets of catalogs and two sets of measurement errors for 
each catalog. 
We find that in all the cases and across a majority of the realizations, 
the quantile $Q_0$ bunches up around $1$. 
Therefore, we compute the log-complement of $Q_0$ for this case 
and show them in \cref{fig:q0_distribution_ngr}. 
We observe that the confidence with which we can exclude \ac{GR} increases with the 
catalog size as well as with smaller measurement errors. 
The bootstrap distribution is what one would use in practice to attach an uncertainty to a claimed deviation. A natural, conservative criterion is to report a deviation from GR only if the lower end of the bootstrap interval on $Q_0$ exceeds a chosen threshold $Q_\ast$, e.g., if the entire central $90\%$ interval lies above $Q_\ast$, so that GR is disfavored at level $Q_\ast$ in at least $95\%$ of resampled catalogs. 
\Cref{fig:q0_distribution} shows why a criterion of this kind is preferable to one based on a single value: even when GR is true, the bootstrap distribution of $Q_0$ can place substantial weight near unity. Because bootstrap intervals carry no guaranteed frequentist coverage~\cite{Pacilio:2023uef}, the false-alarm probability of such a criterion must be calibrated by simulation. Repeating the analysis on many independent catalogs drawn under GR gives the fraction that trigger the criterion for each $Q_\ast$, and repeating it under a non-GR population gives the corresponding detection probability. Together these trace out a receiver-operating-characteristic curve, which could be compared with that obtained from the central value of $Q_0$ alone. We leave this calibration to future work.

One caveat attaches to this construction. 
The Gaussian marginal of \cref{eq:gw_posteriors} assigns nonzero probability to $\sigma^2 < 0$, 
which is why the truncation is needed at all. 
If \ac{GR} holds then $\sigma_{\mathrm{true}}^2 = 0$, 
so $\mathrm{var}(\mu_{\mathrm{obs}})$ approaches
$\sigma_{\mathrm{obs}}^2$, and $\beta \to 0$ leaves half of the approximating mass
outside the support. 
The exact marginal is not Gaussian but a scaled inverse $\chi^2$ distribution in 
$\sigma^2 + \sigma_{\mathrm{obs}}^2$, with $N-3$ degrees of freedom 
for flat priors on $\mu$ and $\sigma^2$, whose skewness falls only as
$\mathcal{O}(N^{-1/2})$. 
Truncating a symmetric stand-in at its own peak
therefore misestimates $\mathcal{Z}$ at that order rather than at
$\mathcal{O}(N^{-1})$. 
This is a limitation of the Gaussian approximation inherited from
\cref{sec:gw_example}, not of the resampling as both bootstraps propagate the
same map and hence, the comparison between them is unaffected.

\section{Analysis of \ac{GWTC} events}
\label{sec:analysis_gwtc}
We now apply both bootstraps to a state-of-the-art test of the nature of the remnant formed in a \ac{BBH} merger. 
The \texttt{pSEOB} test introduces fractional deviations to the frequency and damping time of the 
quasinormal mode of the remnant, and is widely used to constrain the quasinormal mode spectrum with \ac{LVK}
observations~\cite{Ghosh:2021mrv,LIGOScientific:2026wpt,LIGOScientific:2026oim,LIGOScientific:2025wao}.
Taking the fractional deviation $\delta f_{220}$ or $\delta\tau_{220}$ as
the beyond-\ac{GR} parameter $x$ of Sec.~\ref{sec:gw_example}, 
the single-event measurements are combined hierarchically under a Gaussian population model to
constrain its mean $\mu$ and variance $\sigma^2$, 
and consistency with \ac{GR} is quantified by the quantile $Q_0$ of Eq.~\eqref{eq:quantile_def}. 
Confidence intervals on $Q_0$ from the multinomial bootstrap have been reported by the
\ac{LVK} Collaboration using $17$ events from \ac{GWTC}-4~\cite{LIGOScientific:2026wpt}
and $31$ events from \ac{GWTC}-5~\cite{LIGOScientific:2026oim}.
These are the subsets of each catalog passing the selection criteria of the respective
tests-of-\ac{GR} analyses. 
We repeat both analyses with each bootstrap and compare.

Two features of the real data depart from the idealization of \cref{sec:gw_example}. 
The measurement uncertainties $\sigma_{\mathrm{obs},i}$ differ from event to event rather than sharing a common value, 
and the catalogs contain tens rather than hundreds of events, so the $N \gg 1$ expansions
underlying \cref{eq:gw_posteriors,eq:quantile_final} are not well controlled. 
However, neither restriction affects the resampling itself and the weights
of \cref{eq:multinomial,eq:poisson} are drawn without reference to the single-event likelihoods, and
\cref{eq:bootstrap_likelihood} holds for any $p(d_i | \bm{\lambda})$. 
We therefore evaluate $Q_0$ for each realization from the sampled hierarchical
posterior rather than from the closed form of Eq.~\eqref{eq:quantile_final}.

\begin{figure}
	\centering
	\includegraphics[width=\columnwidth]{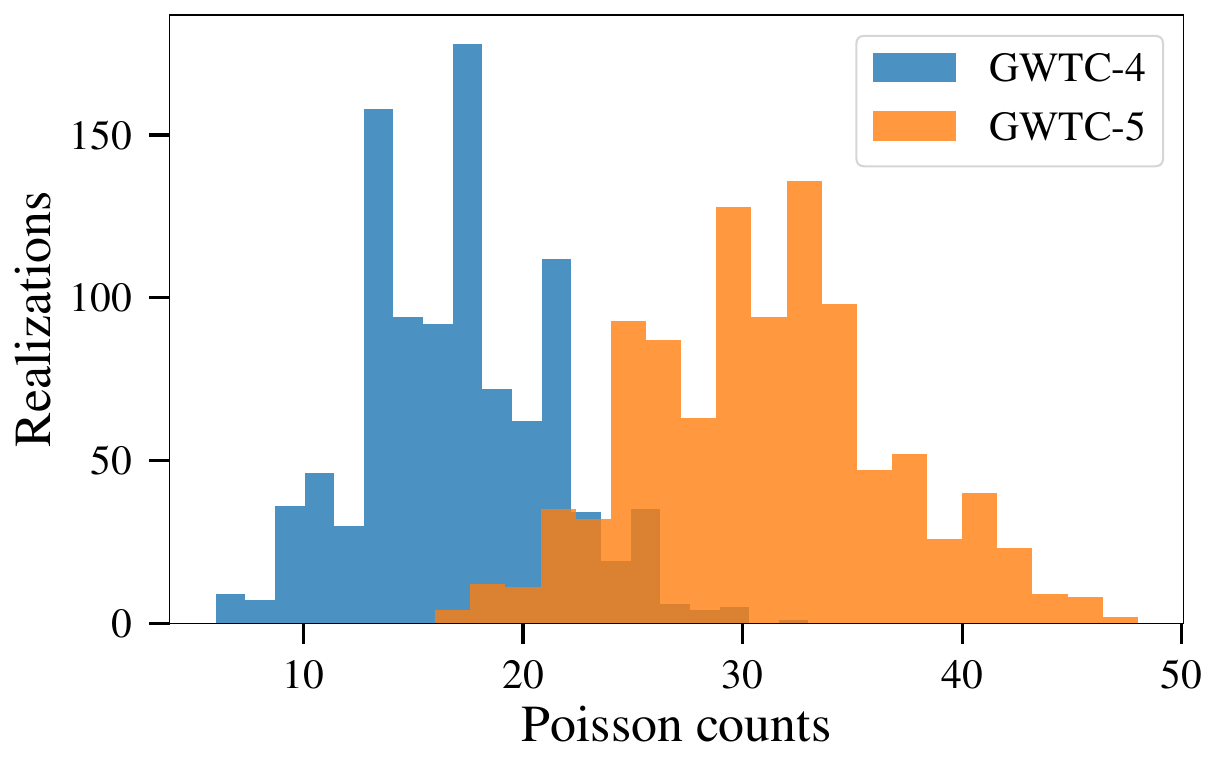}
	\caption{Distribution of the resampled catalog size $N' = \sum_i w_i$ over
		$N_B = 1000$ Poisson bootstrap realizations, for the $31$ ($17$) \ac{GWTC}-5 (\ac{GWTC}-4) events.
		The counts follow a $\mathrm{Poisson}(N)$ distribution, whose mean and variance both equal $N$.}
	\label{fig:gwtc_poisson_counts}
\end{figure}

\Cref{fig:gwtc_poisson_counts} shows the distribution of resampled catalog sizes over 
$N_B = 1000$ Poisson realizations. 
Because $N' = \sum_i w_i$ follows a $\mathrm{Poisson}(N)$ distribution, both its mean and its variance should equal $N$. 
We measure a mean of $30.9$ ($17.0$) and a variance of $32.6$ ($18.2$) for \ac{GWTC}-5 (\ac{GWTC}-4), 
against expected values of $31$ ($17$) for both moments.
The deviations are $0.6\sigma$ and $1.1\sigma$ ($0.0\sigma$ and $1.6\sigma$) 
which are within the sampling errors at $N_B = 1000$.
The fractional spread in catalog size, $1/\sqrt{N} = 0.18$ ($0.24$), is
the finite-$N$ penalty discussed in Sec.~\ref{subsec:poisson}.
Note that no realization came close to the degenerate case $N' = 0$, 
which is expected since its probability $e^{-N}$ is negligible for both catalogs.

Since the \ac{GWTC}-4 events are contained in the \ac{GWTC}-5 catalog,
the Poisson weights also let us update the \ac{GWTC}-4 results using new draws for the $14$ additional
events of \ac{GWTC}-5.
On the other hand, the multinomial analysis had to be redone with 
all $1000$ weight vectors redrawn at the larger catalog size and all $1000$ hierarchical analyses rerun. 
Concretely, for each of the $N_B=1000$ Poisson realizations, we used the \ac{GWTC}-4 hierarchical posterior as the prior for the \ac{GWTC}-5 analysis, so the 17 \ac{GWTC}-4 events did not need to be reanalyzed. 
While we did not include selection effects here, this holds even when they are included.
However, the inclusion of selection effects needs some care because the selection term $\xi(\boldsymbol\lambda)$ in the rate marginalized likelihood is a global property and cannot be sequentially updated.
Nevertheless, this is not a limitation in the full inhomogeneous Poisson process likelihood, which includes the rate~\cite{Wolfe:2026dcq}.

\begin{figure}
	\centering
	\includegraphics[width=\columnwidth]{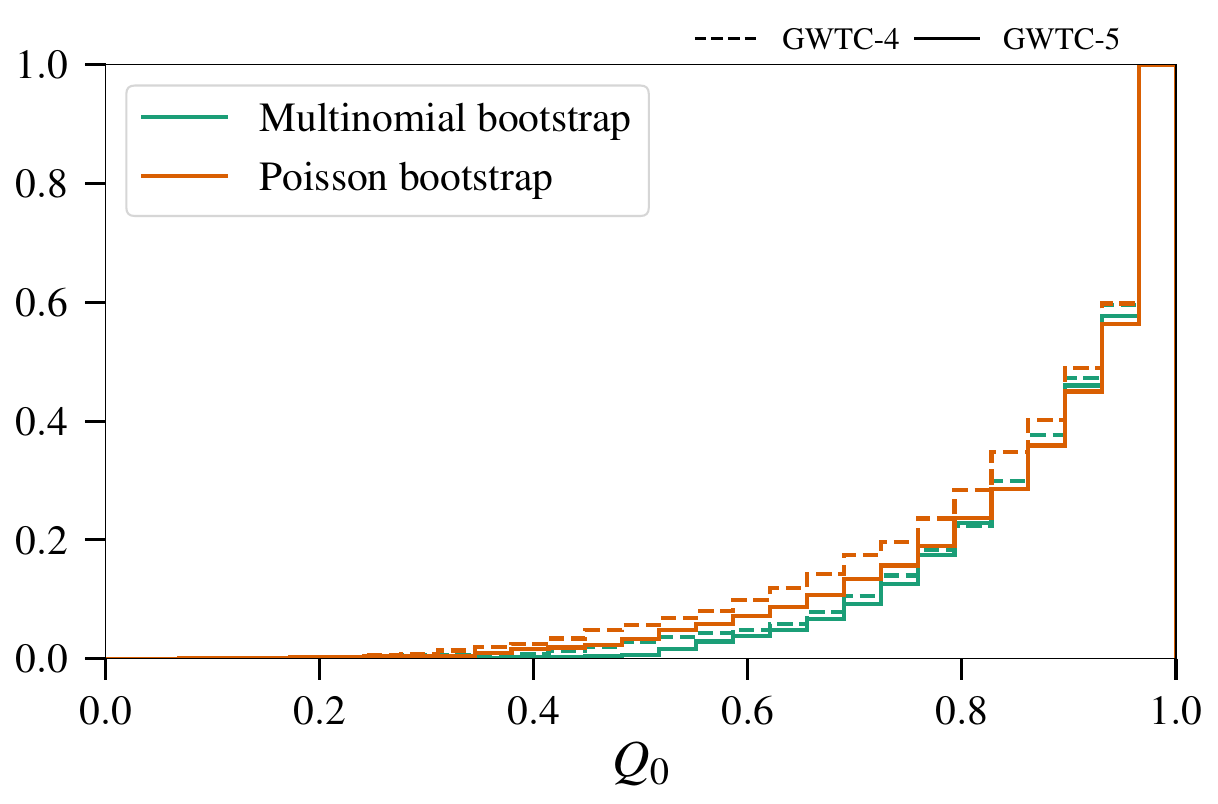}
	\caption{Cumulative histograms of the multinomial and Poisson bootstrap distributions of the \ac{GR}
		quantile $Q_0$, for the $31$ ($17$) \ac{GWTC}-5 (\ac{GWTC}-4) events analyzed by the \ac{LVK} Collaboration, 
		using $N_B = 1000$ realizations of each.}
	\label{fig:gwtc_bootstrap}
\end{figure}

\Cref{fig:gwtc_bootstrap} compares the two bootstrap distributions of $Q_0$ using their cumulative density. 
We find medians of $0.94$ ($0.94$) and $0.95$ ($0.93$) with $90\%$ intervals of
$[0.66, 1]$ ($[0.64, 1]$) and $[0.57, 1]$ ($[0.49, 1]$) for the multinomial and Poisson schemes on
\ac{GWTC}-5 (\ac{GWTC}-4). 
As anticipated, the Poisson bootstrap has an inflated variance compared to the multinomial case for both the catalogs.
A two-sample Kolmogorov-Smirnoff test gives a statistic of 0.045 and 0.076 for them, respectively, 
demonstrating that the two bootstrap distributions are very close to each other, with the statistic decreasing for 
the larger catalog of \ac{GWTC}-5, as expected. 
The reuse of previous computations translates directly into computational savings. 
In this application, the computational cost of hierarchical inference is dominated by the evaluation of the Gaussian mixture model approximations to the single-event terms. 
Therefore, updating the Poisson bootstrap estimates from \ac{GWTC}-4 to \ac{GWTC}-5 incurred only $\approx45\%$ of the cost of a full multinomial reanalysis.
Across the two catalogs, the multinomial bootstrap required evaluating $17 + 31 = 48$ event terms per realization, compared with only $31$ for the Poisson bootstrap.
This corresponds to an overall reduction in computational cost of $\approx35\%$, with cumulative savings increasing with each subsequent catalog update.
However, the ratio of the variance does not follow the expected asymptotic factor of $1 + 1/N$
which is $3.2\%$ at $N = 31$ and $5.9\%$ at $N = 17$. 
This is not surprising since each catalog contains only a few tens of observations. 
Nevertheless, their agreement is sufficient for all practical purposes. 

We remark here that a median of $Q_0\simeq0.94$ places \ac{GR} in the outer part of the population posterior, but does not rule it out conclusively. 
The bootstrap shows that this conclusion is robust to catalog variance.
Thus, the mild tension with GR is not solely a consequence of the particular catalog realization.
The 90\% intervals extend to $Q_0=1$, so some resampled catalogs disfavor GR strongly. 
Our multinomial intervals are consistent with those reported in Refs.~\cite{LIGOScientific:2026wpt,LIGOScientific:2026oim}. 
Previous studies have investigated whether this mild tension arises from systematic effects in the analysis and have explored the impact of population-informed priors~\cite{Payne:2023kwj,Mould:2026nle}.
We reiterate that the bootstrap interval does not provide frequentist coverage, and therefore simulation studies are required to interpret the false-alarm probabilities as described in the previous section.

\section{Conclusion}
\label{sec:conclusion}
Bootstrap methods are gaining popularity in \ac{GW} astronomy as a data-driven way to estimate catalog variance. 
The standard method of resampling with replacement is ideal for fixed datasets,
but since it draws the event multiplicities from a multinomial distribution, 
it is tied to a given catalog.
The multinomial constraint $\sum_i w_i = N$ couples the counts to one another, 
and weights drawn for one catalog are therefore not part of a valid draw for a larger one. 
For the evolving catalogs of \ac{GW} astronomy, this forces the entire ensemble to be regenerated 
and every hierarchical analysis rerun for every observing run.

We have proposed the Poisson bootstrap as a an efficient bootstrap strategy. 
Assigning each event an independent $\mathrm{Poisson}(1)$ weight removes any reference to the catalog size 
and therefore estimates can be updated sequentially.
The two schemes are related since the Poisson bootstrap conditioned on a fixed catalog size reduces to the 
multinomial bootstrap.
We derived the bootstrap distributions of the sample mean and variance under both schemes, for a
standard textbook example and then for a test of \ac{GR}. 
The fluctuating size of the Poisson bootstrap inflates its width by a common factor
$1 + 1/N$ for both estimators, and hence the two methods agree to first order in $1/N$. 
For the mean, that factor happens to cancel the $(N-1)/N$ deficit of the multinomial bootstrap, 
leaving the Poisson bootstrap unbiased for the sampling variance at first order 
while the multinomial bootstrap is not. 
The practical advantage is that each hierarchical analysis can start from the previous one, with the posterior of every Poisson realization serving as the prior for the next catalog, and only the new events need to be analyzed. 
The cost of adding, say, a hundred events is therefore fixed, whereas under the multinomial bootstrap it grows with the total size of the catalog because every realization must be redrawn and reanalyzed from scratch.

We then applied the machinery to the quantile $Q_0$ at which \ac{GR} sits in the population posterior. 
We describe some analytical properties of $Q_0$, as well as its bootstrap distributions for the two 
methods using simulated data.
Applying both bootstraps to the
\texttt{pSEOB} test of the remnant quasinormal mode spectrum, 
using the $17$ \ac{GWTC}-4 and $31$ \ac{GWTC}-5 events analyzed by the \ac{LVK} Collaboration,
we found the two distributions of $Q_0$ agree well. 
The Poisson bootstrap distribution is slightly inflated compared to the multinomial bootstrap, as expected, 
with the agreement improving for the larger catalog of \ac{GWTC}-5. 
For the sequential update of the results to GWTC-5, the Poisson bootstrap reduced the cost by a factor of ${\approx2.2}$ relative to the multinomial analysis, and over $K$ observing runs of comparable size the cumulative saving grows roughly linearly with $K$.

Although we have focussed on tests of \ac{GR}, nothing in the construction is specific to them.
The Poisson bootstrap suits any population analysis for which catalog variance is of interest.
In particular, astrophysical population inference is of immediate interest. 
Using Poisson weights, the results of~\textcite{Corelli:2026thw} 
could be extended to new \acp{GWTC} rather than repeated from scratch.
As \ac{GW} catalogs continue to grow by more than a hundred events per observing run, 
the ability to update rather than repeat is likely to matter more than the small differences between the two schemes.

\begin{acknowledgments}
We thank Matthew Mould for reviewing the draft during the internal \ac{LVK} circulation.
This material is based upon work supported by NSF's LIGO Laboratory which is a major facility fully funded by the National Science Foundation.
\end{acknowledgments}

% \clearpage

\appendix
\section{Properties of multinomial distribution}
\label{sec:properties_multinomial}
We summarize some useful properties of the multinomial distribution used in the main text.
Consider a multinomial random vector with $n$ trials and $N$ equally probable outcomes,
\begin{equation}
	\bm{w} \sim \mathrm{Multinomial}\!\left(n, \{1/N\}_{i=1}^{N}\right) \, .
\end{equation}
The following relations hold:
\begin{enumerate}
	\item $\EX[w_i] = n/N$, 
	\item $\mathrm{Var}[w_i] = n(1 - 1/N) / N$,
	\item $\mathrm{Cov}[w_i, w_j] = -n/N^2$ for $i \neq j$,
	\item $\EX[w_{i_1}^{\underline{a_1}} \cdots w_{i_k}^{\underline{a_k}}] = n^{\underline{a}}/N^a$,
		where $i_1, \ldots, i_k$ are all distinct,
		$a_1, \ldots, a_k$ are nonnegative integers with $a = \sum_{\ell=1}^{k} a_\ell$, and
		$x^{\underline{a}} = x!/(x-a)!$ for $a \leq x$ denotes the falling factorial.
\end{enumerate}

We use the last relation, together with the expansion of ordinary powers in terms of the falling factorial, to obtain the following moments (with $i \neq j$ for the mixed moments):
\begin{align}
	\EX[w_i^2] &= \EX[w_i^{\underline{2}} + w_i^{\underline{1}}] = \frac{n^{\underline{2}}}{N^2} + \frac{n}{N} \, , \\
	\EX[w_i w_j] &= \EX[w_i^{\underline{1}} w_j^{\underline{1}}] = \frac{n^{\underline{2}}}{N^2} \, , \\
	\EX[w_i^4] &= \EX[w_i^{\underline{4}} + 6w_i^{\underline{3}} + 7w_i^{\underline{2}} + w_i^{\underline{1}}] \nonumber \\
		&= \frac{n^{\underline{4}}}{N^4} + 6\frac{n^{\underline{3}}}{N^3} + 7\frac{n^{\underline{2}}}{N^2} + \frac{n}{N} \, , \\
	\EX[w_i^3 w_j] &= \EX[(w_i^{\underline{3}} + 3w_i^{\underline{2}} + w_i^{\underline{1}})w_j^{\underline{1}}] \nonumber \\
		&= \frac{n^{\underline{4}}}{N^4} + 3\frac{n^{\underline{3}}}{N^3} + \frac{n^{\underline{2}}}{N^2} \, , \\
	\EX[w_i^2 w_j^2] &= \EX[(w_i^{\underline{2}} + w_i^{\underline{1}}) (w_j^{\underline{2}} + w_j^{\underline{1}})] \nonumber \\
		&= \frac{n^{\underline{4}}}{N^4} + 2\frac{n^{\underline{3}}}{N^3} + \frac{n^{\underline{2}}}{N^2} \, .
\end{align}
More generally, for all distinct indices $i_1, \ldots, i_k$, we have
\begin{equation}
	\EX[w_{i_1} \cdots w_{i_k}] = \frac{n^{\underline{k}}}{N^k} \, .
\end{equation}

\section{Poisson bootstrap at finite $N$}
\label{app:poisson}

The weights $w_i$ are independent Poisson random variables with unit mean, so their sum $N'=\sum_{i=1}^{N}w_i$ follows a Poisson distribution with mean $N$.
Therefore, a Poisson bootstrap realization is empty, $N' = 0$, with probability $e^{-N}$.
In this case, all weights are identically zero and \cref{eq:mean_poisson,eq:var_poisson} are undefined.
Consequently, the conditional variance of some estimator $\hat{\theta}$ in an empty realization vanishes as well,
\begin{equation}
	\mathrm{Var}[\hat\theta\,|\,N'=0]=0 \, .
\end{equation}
Therefore, the divergence of $\mathbb{E}[1/N']$ is not a divergence of the estimator variance, but an artifact of extending \cref{eq:cond_var_poisson} beyond its domain of validity, $n \geq 1$.

We can account for empty realizations either by discarding them (as done in the main text) or by retaining them and assigning an arbitrary prescribed value to the estimator.
The latter requires an additional convention based on physical arguments rather than on the data alone.
For instance, in Bayesian hierarchical inference, an empty realization can be interpreted as the posterior reducing to the prior in the absence of data.
We consider both treatments below for completeness.

\subsection{Discarding empty realizations}
As in the main text, we discard empty realizations, which amounts to conditioning on $N' > 0$.
Here, instead of relying on an asymptotic expansion in $1/N$, we derive exact expressions valid at finite $N$.
The moments are obtained by averaging over the zero-truncated Poisson distribution.
It is given by conditioning on $N' > 0$,
\begin{equation}
	\begin{aligned}
		\Pr(N'=n\,|\,N' > 0) &= \frac{\Pr(N'=n)}{1-\Pr(N'=0)} \\
			&= \frac{N^n}{n!(e^N-1)} \, ,
		\qquad n > 0 \, .
	\end{aligned}
\end{equation}
Therefore, the inverse moments are given by
\begin{equation}
	\mathbb{E}\!\left[\frac{1}{N'^{\,k}} \,\middle|\,N'\geq1\right] = \frac{1}{e^N-1} \sum_{n=1}^{\infty}\frac{N^n}{n!\,n^k} \, ,
\end{equation}
whose large-$N$ expansions are used in the main text, but can be easily replaced using the exact expression for small catalogs.

We note that in sequential updating of the bootstrap estimate, empty realizations may be excluded from the estimator calculation at a given stage but should not be permanently removed from the bootstrap ensemble. 
This is because an initially empty realization can become nonempty when a newly added data point is assigned a nonzero weight.

\subsection{Retaining empty realizations}
In a hierarchical Bayesian analysis, the posterior for an empty realization can be equated to the prior. 
In this case, the estimator for the empty catalog can be fixed to the corresponding point estimate derived from the prior, say $c$.
The unconditional moments of some estimator $\hat{\theta}$ would then be
\begin{align}
	\mathbb{E}[\hat\theta] &= (1-e^{-N})\mathbb{E}[\hat\theta\,|\,N'\geq1] + e^{-N} c \, , \\
	\mathrm{Var}[\hat\theta] &= (1-e^{-N})\mathrm{Var}[\hat\theta\,|\,N'\geq1] \nonumber\\
		&\quad+ e^{-N}(1-e^{-N}) \left(\mathbb{E}[\hat\theta\,|\,N'\geq1]-c\right)^2 \, .
\end{align}
These expressions remain finite for finite $c$.

\bibliography{references}% Produces the bibliography via BibTeX.

\begin{thebibliography}{40}%
\makeatletter
\providecommand \@ifxundefined [1]{%
 \@ifx{#1\undefined}
}%
\providecommand \@ifnum [1]{%
 \ifnum #1\expandafter \@firstoftwo
 \else \expandafter \@secondoftwo
 \fi
}%
\providecommand \@ifx [1]{%
 \ifx #1\expandafter \@firstoftwo
 \else \expandafter \@secondoftwo
 \fi
}%
\providecommand \natexlab [1]{#1}%
\providecommand \enquote  [1]{``#1''}%
\providecommand \bibnamefont  [1]{#1}%
\providecommand \bibfnamefont [1]{#1}%
\providecommand \citenamefont [1]{#1}%
\providecommand \href@noop [0]{\@secondoftwo}%
\providecommand \href [0]{\begingroup \@sanitize@url \@href}%
\providecommand \@href[1]{\@@startlink{#1}\@@href}%
\providecommand \@@href[1]{\endgroup#1\@@endlink}%
\providecommand \@sanitize@url [0]{\catcode `\\12\catcode `\$12\catcode
  `\&12\catcode `\#12\catcode `\^12\catcode `\_12\catcode `\%12\relax}%
\providecommand \@@startlink[1]{}%
\providecommand \@@endlink[0]{}%
\providecommand \url  [0]{\begingroup\@sanitize@url \@url }%
\providecommand \@url [1]{\endgroup\@href {#1}{\urlprefix }}%
\providecommand \urlprefix  [0]{URL }%
\providecommand \Eprint [0]{\href }%
\providecommand \doibase [0]{https://doi.org/}%
\providecommand \selectlanguage [0]{\@gobble}%
\providecommand \bibinfo  [0]{\@secondoftwo}%
\providecommand \bibfield  [0]{\@secondoftwo}%
\providecommand \translation [1]{[#1]}%
\providecommand \BibitemOpen [0]{}%
\providecommand \bibitemStop [0]{}%
\providecommand \bibitemNoStop [0]{.\EOS\space}%
\providecommand \EOS [0]{\spacefactor3000\relax}%
\providecommand \BibitemShut  [1]{\csname bibitem#1\endcsname}%
\let\auto@bib@innerbib\@empty
%</preamble>
\bibitem [{\citenamefont {Mandel}\ \emph {et~al.}(2019)\citenamefont {Mandel},
  \citenamefont {Farr},\ and\ \citenamefont {Gair}}]{Mandel:2018mve}%
  \BibitemOpen
  \bibfield  {author} {\bibinfo {author} {\bibfnamefont {I.}~\bibnamefont
  {Mandel}}, \bibinfo {author} {\bibfnamefont {W.~M.}\ \bibnamefont {Farr}},\
  and\ \bibinfo {author} {\bibfnamefont {J.~R.}\ \bibnamefont {Gair}},\
  }\bibfield  {title} {\bibinfo {title} {{Extracting distribution parameters
  from multiple uncertain observations with selection biases}},\ }\href
  {https://doi.org/10.1093/mnras/stz896} {\bibfield  {journal} {\bibinfo
  {journal} {Mon. Not. Roy. Astron. Soc.}\ }\textbf {\bibinfo {volume} {486}},\
  \bibinfo {pages} {1086} (\bibinfo {year} {2019})},\ \Eprint
  {https://arxiv.org/abs/1809.02063} {arXiv:1809.02063 [physics.data-an]}
  \BibitemShut {NoStop}%
\bibitem [{\citenamefont {Vitale}\ \emph {et~al.}(2020)\citenamefont {Vitale},
  \citenamefont {Gerosa}, \citenamefont {Farr},\ and\ \citenamefont
  {Taylor}}]{Vitale:2020aaz}%
  \BibitemOpen
  \bibfield  {author} {\bibinfo {author} {\bibfnamefont {S.}~\bibnamefont
  {Vitale}}, \bibinfo {author} {\bibfnamefont {D.}~\bibnamefont {Gerosa}},
  \bibinfo {author} {\bibfnamefont {W.~M.}\ \bibnamefont {Farr}},\ and\
  \bibinfo {author} {\bibfnamefont {S.~R.}\ \bibnamefont {Taylor}},\ }\bibfield
   {title} {\bibinfo {title} {{Inferring the properties of a population of
  compact binaries in presence of selection effects}}\ }\href
  {https://doi.org/10.1007/978-981-15-4702-7\_45-1}
  {10.1007/978-981-15-4702-7\_45-1} (\bibinfo {year} {2020}),\ \Eprint
  {https://arxiv.org/abs/2007.05579} {arXiv:2007.05579 [astro-ph.IM]}
  \BibitemShut {NoStop}%
\bibitem [{\citenamefont {Romero-Shaw}\ \emph {et~al.}(2022)\citenamefont
  {Romero-Shaw}, \citenamefont {Thrane},\ and\ \citenamefont
  {Lasky}}]{Romero-Shaw:2022ctb}%
  \BibitemOpen
  \bibfield  {author} {\bibinfo {author} {\bibfnamefont {I.~M.}\ \bibnamefont
  {Romero-Shaw}}, \bibinfo {author} {\bibfnamefont {E.}~\bibnamefont
  {Thrane}},\ and\ \bibinfo {author} {\bibfnamefont {P.~D.}\ \bibnamefont
  {Lasky}},\ }\bibfield  {title} {\bibinfo {title} {{When models fail: An
  introduction to posterior predictive checks and model misspecification in
  gravitational-wave astronomy}},\ }\href
  {https://doi.org/10.1017/pasa.2022.24} {\bibfield  {journal} {\bibinfo
  {journal} {Publ. Astron. Soc. Austral.}\ }\textbf {\bibinfo {volume} {39}},\
  \bibinfo {pages} {e025} (\bibinfo {year} {2022})},\ \Eprint
  {https://arxiv.org/abs/2202.05479} {arXiv:2202.05479 [astro-ph.IM]}
  \BibitemShut {NoStop}%
\bibitem [{\citenamefont {Farah}\ \emph {et~al.}(2023)\citenamefont {Farah},
  \citenamefont {Edelman}, \citenamefont {Zevin}, \citenamefont {Fishbach},
  \citenamefont {Ezquiaga}, \citenamefont {Farr},\ and\ \citenamefont
  {Holz}}]{Farah:2023vsc}%
  \BibitemOpen
  \bibfield  {author} {\bibinfo {author} {\bibfnamefont {A.~M.}\ \bibnamefont
  {Farah}}, \bibinfo {author} {\bibfnamefont {B.}~\bibnamefont {Edelman}},
  \bibinfo {author} {\bibfnamefont {M.}~\bibnamefont {Zevin}}, \bibinfo
  {author} {\bibfnamefont {M.}~\bibnamefont {Fishbach}}, \bibinfo {author}
  {\bibfnamefont {J.~M.}\ \bibnamefont {Ezquiaga}}, \bibinfo {author}
  {\bibfnamefont {B.}~\bibnamefont {Farr}},\ and\ \bibinfo {author}
  {\bibfnamefont {D.~E.}\ \bibnamefont {Holz}},\ }\bibfield  {title} {\bibinfo
  {title} {{Things That Might Go Bump in the Night: Assessing Structure in the
  Binary Black Hole Mass Spectrum}},\ }\href
  {https://doi.org/10.3847/1538-4357/aced02} {\bibfield  {journal} {\bibinfo
  {journal} {Astrophys. J.}\ }\textbf {\bibinfo {volume} {955}},\ \bibinfo
  {pages} {107} (\bibinfo {year} {2023})},\ \Eprint
  {https://arxiv.org/abs/2301.00834} {arXiv:2301.00834 [astro-ph.HE]}
  \BibitemShut {NoStop}%
\bibitem [{\citenamefont {Vitale}\ and\ \citenamefont
  {Mould}(2025)}]{Vitale:2025lms}%
  \BibitemOpen
  \bibfield  {author} {\bibinfo {author} {\bibfnamefont {S.}~\bibnamefont
  {Vitale}}\ and\ \bibinfo {author} {\bibfnamefont {M.}~\bibnamefont {Mould}}
  (\bibinfo {collaboration} {Society of Physicists Interested in Non-aligned
  Spins, SPINS, (Society of Physicists Interested in Non-aligned Spins,
  SPINS){\textdagger}}),\ }\bibfield  {title} {\bibinfo {title} {{Long road to
  alignment: Measuring black hole spin orientation with expanding
  gravitational-wave datasets}},\ }\href {https://doi.org/10.1103/drsl-n3wz}
  {\bibfield  {journal} {\bibinfo  {journal} {Phys. Rev. D}\ }\textbf {\bibinfo
  {volume} {112}},\ \bibinfo {pages} {083015} (\bibinfo {year} {2025})},\
  \Eprint {https://arxiv.org/abs/2505.14875} {arXiv:2505.14875 [astro-ph.HE]}
  \BibitemShut {NoStop}%
\bibitem [{\citenamefont {Mould}\ \emph
  {et~al.}(2026{\natexlab{a}})\citenamefont {Mould}, \citenamefont {Heinzel},
  \citenamefont {Alvarez-Lopez}, \citenamefont {Plunkett}, \citenamefont
  {Wolfe},\ and\ \citenamefont {Vitale}}]{Mould:2026sww}%
  \BibitemOpen
  \bibfield  {author} {\bibinfo {author} {\bibfnamefont {M.}~\bibnamefont
  {Mould}}, \bibinfo {author} {\bibfnamefont {J.}~\bibnamefont {Heinzel}},
  \bibinfo {author} {\bibfnamefont {S.}~\bibnamefont {Alvarez-Lopez}}, \bibinfo
  {author} {\bibfnamefont {C.}~\bibnamefont {Plunkett}}, \bibinfo {author}
  {\bibfnamefont {N.~E.}\ \bibnamefont {Wolfe}},\ and\ \bibinfo {author}
  {\bibfnamefont {S.}~\bibnamefont {Vitale}},\ }\bibfield  {title} {\bibinfo
  {title} {{Measurement prospects for the pair-instability mass cutoff with
  gravitational waves}},\ }\href {https://doi.org/10.1103/sqy9-nnqq} {\bibfield
   {journal} {\bibinfo  {journal} {Phys. Rev. D}\ }\textbf {\bibinfo {volume}
  {113}},\ \bibinfo {pages} {103021} (\bibinfo {year} {2026}{\natexlab{a}})},\
  \Eprint {https://arxiv.org/abs/2602.11282} {arXiv:2602.11282 [astro-ph.HE]}
  \BibitemShut {NoStop}%
\bibitem [{\citenamefont {Callister}\ \emph {et~al.}(2021)\citenamefont
  {Callister}, \citenamefont {Haster}, \citenamefont {Ng}, \citenamefont
  {Vitale},\ and\ \citenamefont {Farr}}]{Callister:2021fpo}%
  \BibitemOpen
  \bibfield  {author} {\bibinfo {author} {\bibfnamefont {T.~A.}\ \bibnamefont
  {Callister}}, \bibinfo {author} {\bibfnamefont {C.-J.}\ \bibnamefont
  {Haster}}, \bibinfo {author} {\bibfnamefont {K.~K.~Y.}\ \bibnamefont {Ng}},
  \bibinfo {author} {\bibfnamefont {S.}~\bibnamefont {Vitale}},\ and\ \bibinfo
  {author} {\bibfnamefont {W.~M.}\ \bibnamefont {Farr}},\ }\bibfield  {title}
  {\bibinfo {title} {{Who Ordered That? Unequal-mass Binary Black Hole Mergers
  Have Larger Effective Spins}},\ }\href
  {https://doi.org/10.3847/2041-8213/ac2ccc} {\bibfield  {journal} {\bibinfo
  {journal} {Astrophys. J. Lett.}\ }\textbf {\bibinfo {volume} {922}},\
  \bibinfo {pages} {L5} (\bibinfo {year} {2021})},\ \Eprint
  {https://arxiv.org/abs/2106.00521} {arXiv:2106.00521 [astro-ph.HE]}
  \BibitemShut {NoStop}%
\bibitem [{\citenamefont {Efron}(1979)}]{Efron:1979}%
  \BibitemOpen
  \bibfield  {author} {\bibinfo {author} {\bibfnamefont {B.}~\bibnamefont
  {Efron}},\ }\bibfield  {title} {\bibinfo {title} {{Bootstrap Methods: Another
  Look at the Jackknife}},\ }\href {https://doi.org/10.1214/aos/1176344552}
  {\bibfield  {journal} {\bibinfo  {journal} {The Annals of Statistics}\
  }\textbf {\bibinfo {volume} {7}},\ \bibinfo {pages} {1} (\bibinfo {year}
  {1979})}\BibitemShut {NoStop}%
\bibitem [{\citenamefont {Pacilio}\ \emph {et~al.}(2024)\citenamefont
  {Pacilio}, \citenamefont {Gerosa},\ and\ \citenamefont
  {Bhagwat}}]{Pacilio:2023uef}%
  \BibitemOpen
  \bibfield  {author} {\bibinfo {author} {\bibfnamefont {C.}~\bibnamefont
  {Pacilio}}, \bibinfo {author} {\bibfnamefont {D.}~\bibnamefont {Gerosa}},\
  and\ \bibinfo {author} {\bibfnamefont {S.}~\bibnamefont {Bhagwat}},\
  }\bibfield  {title} {\bibinfo {title} {{Catalog variance of testing general
  relativity with gravitational-wave data}},\ }\href
  {https://doi.org/10.1103/PhysRevD.109.L081302} {\bibfield  {journal}
  {\bibinfo  {journal} {Phys. Rev. D}\ }\textbf {\bibinfo {volume} {109}},\
  \bibinfo {pages} {L081302} (\bibinfo {year} {2024})},\ \Eprint
  {https://arxiv.org/abs/2310.03811} {arXiv:2310.03811 [gr-qc]} \BibitemShut
  {NoStop}%
\bibitem [{\citenamefont {Brito}\ \emph {et~al.}(2018)\citenamefont {Brito},
  \citenamefont {Buonanno},\ and\ \citenamefont {Raymond}}]{Brito:2018rfr}%
  \BibitemOpen
  \bibfield  {author} {\bibinfo {author} {\bibfnamefont {R.}~\bibnamefont
  {Brito}}, \bibinfo {author} {\bibfnamefont {A.}~\bibnamefont {Buonanno}},\
  and\ \bibinfo {author} {\bibfnamefont {V.}~\bibnamefont {Raymond}},\
  }\bibfield  {title} {\bibinfo {title} {{Black-hole Spectroscopy by Making
  Full Use of Gravitational-Wave Modeling}},\ }\href
  {https://doi.org/10.1103/PhysRevD.98.084038} {\bibfield  {journal} {\bibinfo
  {journal} {Phys. Rev. D}\ }\textbf {\bibinfo {volume} {98}},\ \bibinfo
  {pages} {084038} (\bibinfo {year} {2018})},\ \Eprint
  {https://arxiv.org/abs/1805.00293} {arXiv:1805.00293 [gr-qc]} \BibitemShut
  {NoStop}%
\bibitem [{\citenamefont {Ghosh}\ \emph {et~al.}(2021)\citenamefont {Ghosh},
  \citenamefont {Brito},\ and\ \citenamefont {Buonanno}}]{Ghosh:2021mrv}%
  \BibitemOpen
  \bibfield  {author} {\bibinfo {author} {\bibfnamefont {A.}~\bibnamefont
  {Ghosh}}, \bibinfo {author} {\bibfnamefont {R.}~\bibnamefont {Brito}},\ and\
  \bibinfo {author} {\bibfnamefont {A.}~\bibnamefont {Buonanno}},\ }\bibfield
  {title} {\bibinfo {title} {{Constraints on quasinormal-mode frequencies with
  LIGO-Virgo binary{\textendash}black-hole observations}},\ }\href
  {https://doi.org/10.1103/PhysRevD.103.124041} {\bibfield  {journal} {\bibinfo
   {journal} {Phys. Rev. D}\ }\textbf {\bibinfo {volume} {103}},\ \bibinfo
  {pages} {124041} (\bibinfo {year} {2021})},\ \Eprint
  {https://arxiv.org/abs/2104.01906} {arXiv:2104.01906 [gr-qc]} \BibitemShut
  {NoStop}%
\bibitem [{\citenamefont {Maggio}\ \emph {et~al.}(2023)\citenamefont {Maggio},
  \citenamefont {Silva}, \citenamefont {Buonanno},\ and\ \citenamefont
  {Ghosh}}]{Maggio:2022hre}%
  \BibitemOpen
  \bibfield  {author} {\bibinfo {author} {\bibfnamefont {E.}~\bibnamefont
  {Maggio}}, \bibinfo {author} {\bibfnamefont {H.~O.}\ \bibnamefont {Silva}},
  \bibinfo {author} {\bibfnamefont {A.}~\bibnamefont {Buonanno}},\ and\
  \bibinfo {author} {\bibfnamefont {A.}~\bibnamefont {Ghosh}},\ }\bibfield
  {title} {\bibinfo {title} {{Tests of general relativity in the nonlinear
  regime: A parametrized plunge-merger-ringdown gravitational waveform
  model}},\ }\href {https://doi.org/10.1103/PhysRevD.108.024043} {\bibfield
  {journal} {\bibinfo  {journal} {Phys. Rev. D}\ }\textbf {\bibinfo {volume}
  {108}},\ \bibinfo {pages} {024043} (\bibinfo {year} {2023})},\ \Eprint
  {https://arxiv.org/abs/2212.09655} {arXiv:2212.09655 [gr-qc]} \BibitemShut
  {NoStop}%
\bibitem [{\citenamefont {Pompili}\ \emph {et~al.}(2025)\citenamefont
  {Pompili}, \citenamefont {Maggio}, \citenamefont {Silva},\ and\ \citenamefont
  {Buonanno}}]{Pompili:2025cdc}%
  \BibitemOpen
  \bibfield  {author} {\bibinfo {author} {\bibfnamefont {L.}~\bibnamefont
  {Pompili}}, \bibinfo {author} {\bibfnamefont {E.}~\bibnamefont {Maggio}},
  \bibinfo {author} {\bibfnamefont {H.~O.}\ \bibnamefont {Silva}},\ and\
  \bibinfo {author} {\bibfnamefont {A.}~\bibnamefont {Buonanno}},\ }\bibfield
  {title} {\bibinfo {title} {{Parametrized spin-precessing
  inspiral-merger-ringdown waveform model for tests of general relativity}},\
  }\href {https://doi.org/10.1103/ng8w-98sz} {\bibfield  {journal} {\bibinfo
  {journal} {Phys. Rev. D}\ }\textbf {\bibinfo {volume} {111}},\ \bibinfo
  {pages} {124040} (\bibinfo {year} {2025})},\ \Eprint
  {https://arxiv.org/abs/2504.10130} {arXiv:2504.10130 [gr-qc]} \BibitemShut
  {NoStop}%
\bibitem [{\citenamefont {Aasi}\ \emph {et~al.}(2015)\citenamefont {Aasi} \emph
  {et~al.}}]{LIGOScientific:2014pky}%
  \BibitemOpen
  \bibfield  {author} {\bibinfo {author} {\bibfnamefont {J.}~\bibnamefont
  {Aasi}} \emph {et~al.} (\bibinfo {collaboration} {LIGO Scientific}),\
  }\bibfield  {title} {\bibinfo {title} {{Advanced LIGO}},\ }\href
  {https://doi.org/10.1088/0264-9381/32/7/074001} {\bibfield  {journal}
  {\bibinfo  {journal} {Class. Quant. Grav.}\ }\textbf {\bibinfo {volume}
  {32}},\ \bibinfo {pages} {074001} (\bibinfo {year} {2015})},\ \Eprint
  {https://arxiv.org/abs/1411.4547} {arXiv:1411.4547 [gr-qc]} \BibitemShut
  {NoStop}%
\bibitem [{\citenamefont {Acernese}\ \emph {et~al.}(2015)\citenamefont
  {Acernese} \emph {et~al.}}]{VIRGO:2014yos}%
  \BibitemOpen
  \bibfield  {author} {\bibinfo {author} {\bibfnamefont {F.}~\bibnamefont
  {Acernese}} \emph {et~al.} (\bibinfo {collaboration} {VIRGO}),\ }\bibfield
  {title} {\bibinfo {title} {{Advanced Virgo: a second-generation
  interferometric gravitational wave detector}},\ }\href
  {https://doi.org/10.1088/0264-9381/32/2/024001} {\bibfield  {journal}
  {\bibinfo  {journal} {Class. Quant. Grav.}\ }\textbf {\bibinfo {volume}
  {32}},\ \bibinfo {pages} {024001} (\bibinfo {year} {2015})},\ \Eprint
  {https://arxiv.org/abs/1408.3978} {arXiv:1408.3978 [gr-qc]} \BibitemShut
  {NoStop}%
\bibitem [{\citenamefont {Akutsu}\ \emph {et~al.}(2021)\citenamefont {Akutsu}
  \emph {et~al.}}]{KAGRA:2020tym}%
  \BibitemOpen
  \bibfield  {author} {\bibinfo {author} {\bibfnamefont {T.}~\bibnamefont
  {Akutsu}} \emph {et~al.} (\bibinfo {collaboration} {KAGRA}),\ }\bibfield
  {title} {\bibinfo {title} {{Overview of KAGRA: Detector design and
  construction history}},\ }\href {https://doi.org/10.1093/ptep/ptaa125}
  {\bibfield  {journal} {\bibinfo  {journal} {PTEP}\ }\textbf {\bibinfo
  {volume} {2021}},\ \bibinfo {pages} {05A101} (\bibinfo {year} {2021})},\
  \Eprint {https://arxiv.org/abs/2005.05574} {arXiv:2005.05574
  [physics.ins-det]} \BibitemShut {NoStop}%
\bibitem [{\citenamefont {Abac}\ \emph
  {et~al.}(2026{\natexlab{a}})\citenamefont {Abac} \emph
  {et~al.}}]{LIGOScientific:2026wpt}%
  \BibitemOpen
  \bibfield  {author} {\bibinfo {author} {\bibfnamefont {A.~G.}\ \bibnamefont
  {Abac}} \emph {et~al.} (\bibinfo {collaboration} {LIGO Scientific, VIRGO,
  KAGRA}),\ }\bibfield  {title} {\bibinfo {title} {{GWTC-4.0: Tests of General
  Relativity. III. Tests of the Remnants}},\ }\href@noop {} {\  (\bibinfo
  {year} {2026}{\natexlab{a}})},\ \Eprint {https://arxiv.org/abs/2603.19021}
  {arXiv:2603.19021 [gr-qc]} \BibitemShut {NoStop}%
\bibitem [{\citenamefont {Abac}\ \emph
  {et~al.}(2026{\natexlab{b}})\citenamefont {Abac} \emph
  {et~al.}}]{LIGOScientific:2026oim}%
  \BibitemOpen
  \bibfield  {author} {\bibinfo {author} {\bibfnamefont {A.~G.}\ \bibnamefont
  {Abac}} \emph {et~al.} (\bibinfo {collaboration} {LIGO Scientific, VIRGO,
  KAGRA}),\ }\bibfield  {title} {\bibinfo {title} {{GWTC-5.0: Tests of General
  Relativity}},\ }\href@noop {} {\  (\bibinfo {year} {2026}{\natexlab{b}})},\
  \Eprint {https://arxiv.org/abs/2607.19293} {arXiv:2607.19293 [gr-qc]}
  \BibitemShut {NoStop}%
\bibitem [{\citenamefont {Corelli}\ \emph {et~al.}(2026)\citenamefont
  {Corelli}, \citenamefont {Gerosa}, \citenamefont {Mould},\ and\ \citenamefont
  {Fabbri}}]{Corelli:2026thw}%
  \BibitemOpen
  \bibfield  {author} {\bibinfo {author} {\bibfnamefont {A.}~\bibnamefont
  {Corelli}}, \bibinfo {author} {\bibfnamefont {D.}~\bibnamefont {Gerosa}},
  \bibinfo {author} {\bibfnamefont {M.}~\bibnamefont {Mould}},\ and\ \bibinfo
  {author} {\bibfnamefont {C.~M.}\ \bibnamefont {Fabbri}},\ }\bibfield  {title}
  {\bibinfo {title} {{Variance of gravitational-wave populations}},\
  }\href@noop {} {\  (\bibinfo {year} {2026})},\ \Eprint
  {https://arxiv.org/abs/2603.00239} {arXiv:2603.00239 [astro-ph.HE]}
  \BibitemShut {NoStop}%
\bibitem [{\citenamefont {Wolfe}\ \emph {et~al.}(2026)\citenamefont {Wolfe},
  \citenamefont {Mould}, \citenamefont {Veitch},\ and\ \citenamefont
  {Vitale}}]{Wolfe:2026dcq}%
  \BibitemOpen
  \bibfield  {author} {\bibinfo {author} {\bibfnamefont {N.~E.}\ \bibnamefont
  {Wolfe}}, \bibinfo {author} {\bibfnamefont {M.}~\bibnamefont {Mould}},
  \bibinfo {author} {\bibfnamefont {J.}~\bibnamefont {Veitch}},\ and\ \bibinfo
  {author} {\bibfnamefont {S.}~\bibnamefont {Vitale}},\ }\bibfield  {title}
  {\bibinfo {title} {{Neural Bayesian updates to populations with growing
  gravitational-wave catalogs}}\ }\href {https://doi.org/10.1103/jzm3-yg88}
  {10.1103/jzm3-yg88} (\bibinfo {year} {2026}),\ \Eprint
  {https://arxiv.org/abs/2602.20277} {arXiv:2602.20277 [astro-ph.IM]}
  \BibitemShut {NoStop}%
\bibitem [{\citenamefont {Wouters}\ \emph {et~al.}(2026)\citenamefont
  {Wouters}, \citenamefont {Ng}, \citenamefont {Koehn}, \citenamefont
  {Gittins}, \citenamefont {Pang}, \citenamefont {Dietrich},\ and\
  \citenamefont {Van Den~Broeck}}]{Wouters:2026nbh}%
  \BibitemOpen
  \bibfield  {author} {\bibinfo {author} {\bibfnamefont {T.}~\bibnamefont
  {Wouters}}, \bibinfo {author} {\bibfnamefont {T.~C.~K.}\ \bibnamefont {Ng}},
  \bibinfo {author} {\bibfnamefont {H.}~\bibnamefont {Koehn}}, \bibinfo
  {author} {\bibfnamefont {F.}~\bibnamefont {Gittins}}, \bibinfo {author}
  {\bibfnamefont {P.~T.~H.}\ \bibnamefont {Pang}}, \bibinfo {author}
  {\bibfnamefont {T.}~\bibnamefont {Dietrich}},\ and\ \bibinfo {author}
  {\bibfnamefont {C.}~\bibnamefont {Van Den~Broeck}},\ }\bibfield  {title}
  {\bibinfo {title} {{Scalable and sequential inference of the neutron star
  equation of state with the Einstein Telescope}},\ }\href@noop {} {\
  (\bibinfo {year} {2026})},\ \Eprint {https://arxiv.org/abs/2610.07975}
  {arXiv:2610.07975 [astro-ph.HE]} \BibitemShut {NoStop}%
\bibitem [{\citenamefont {Papadopoulos}\ \emph {et~al.}(2026)\citenamefont
  {Papadopoulos}, \citenamefont {Williams}, \citenamefont {Chapman-Bird},
  \citenamefont {Gray},\ and\ \citenamefont
  {Messenger}}]{Papadopoulos:2026azr}%
  \BibitemOpen
  \bibfield  {author} {\bibinfo {author} {\bibfnamefont {A.}~\bibnamefont
  {Papadopoulos}}, \bibinfo {author} {\bibfnamefont {M.~J.}\ \bibnamefont
  {Williams}}, \bibinfo {author} {\bibfnamefont {C.~E.~A.}\ \bibnamefont
  {Chapman-Bird}}, \bibinfo {author} {\bibfnamefont {R.}~\bibnamefont {Gray}},\
  and\ \bibinfo {author} {\bibfnamefont {C.}~\bibnamefont {Messenger}},\
  }\bibfield  {title} {\bibinfo {title} {{Efficient Standard Siren Cosmological
  Inference with Posterior Reuse}},\ }\href@noop {} {\  (\bibinfo {year}
  {2026})},\ \Eprint {https://arxiv.org/abs/2611.16697} {arXiv:2611.16697
  [astro-ph.CO]} \BibitemShut {NoStop}%
\bibitem [{\citenamefont {Hanley}\ and\ \citenamefont
  {MacGibbon}(2006)}]{HANLEY200657}%
  \BibitemOpen
  \bibfield  {author} {\bibinfo {author} {\bibfnamefont {J.~A.}\ \bibnamefont
  {Hanley}}\ and\ \bibinfo {author} {\bibfnamefont {B.}~\bibnamefont
  {MacGibbon}},\ }\bibfield  {title} {\bibinfo {title} {Creating non-parametric
  bootstrap samples using poisson frequencies},\ }\href
  {https://doi.org/https://doi.org/10.1016/j.cmpb.2006.04.006} {\bibfield
  {journal} {\bibinfo  {journal} {Computer Methods and Programs in
  Biomedicine}\ }\textbf {\bibinfo {volume} {83}},\ \bibinfo {pages} {57}
  (\bibinfo {year} {2006})}\BibitemShut {NoStop}%
\bibitem [{\citenamefont {Sadiq}\ \emph {et~al.}(2022)\citenamefont {Sadiq},
  \citenamefont {Dent},\ and\ \citenamefont {Wysocki}}]{Sadiq:2021fin}%
  \BibitemOpen
  \bibfield  {author} {\bibinfo {author} {\bibfnamefont {J.}~\bibnamefont
  {Sadiq}}, \bibinfo {author} {\bibfnamefont {T.}~\bibnamefont {Dent}},\ and\
  \bibinfo {author} {\bibfnamefont {D.}~\bibnamefont {Wysocki}},\ }\bibfield
  {title} {\bibinfo {title} {{Flexible and fast estimation of binary merger
  population distributions with an adaptive kernel density estimator}},\ }\href
  {https://doi.org/10.1103/PhysRevD.105.123014} {\bibfield  {journal} {\bibinfo
   {journal} {Phys. Rev. D}\ }\textbf {\bibinfo {volume} {105}},\ \bibinfo
  {pages} {123014} (\bibinfo {year} {2022})},\ \Eprint
  {https://arxiv.org/abs/2112.12659} {arXiv:2112.12659 [gr-qc]} \BibitemShut
  {NoStop}%
\bibitem [{\citenamefont {Sadiq}\ \emph {et~al.}(2024)\citenamefont {Sadiq},
  \citenamefont {Dent},\ and\ \citenamefont {Gieles}}]{Sadiq:2023zee}%
  \BibitemOpen
  \bibfield  {author} {\bibinfo {author} {\bibfnamefont {J.}~\bibnamefont
  {Sadiq}}, \bibinfo {author} {\bibfnamefont {T.}~\bibnamefont {Dent}},\ and\
  \bibinfo {author} {\bibfnamefont {M.}~\bibnamefont {Gieles}},\ }\bibfield
  {title} {\bibinfo {title} {{Binary Vision: The Mass Distribution of Merging
  Binary Black Holes via Iterative Density Estimation}},\ }\href
  {https://doi.org/10.3847/1538-4357/ad0ce6} {\bibfield  {journal} {\bibinfo
  {journal} {Astrophys. J.}\ }\textbf {\bibinfo {volume} {960}},\ \bibinfo
  {pages} {65} (\bibinfo {year} {2024})},\ \Eprint
  {https://arxiv.org/abs/2307.12092} {arXiv:2307.12092 [astro-ph.HE]}
  \BibitemShut {NoStop}%
\bibitem [{\citenamefont {Sadiq}\ \emph
  {et~al.}(2025{\natexlab{a}})\citenamefont {Sadiq}, \citenamefont {Dey},
  \citenamefont {Dent},\ and\ \citenamefont {Barausse}}]{Sadiq:2024xsz}%
  \BibitemOpen
  \bibfield  {author} {\bibinfo {author} {\bibfnamefont {J.}~\bibnamefont
  {Sadiq}}, \bibinfo {author} {\bibfnamefont {K.}~\bibnamefont {Dey}}, \bibinfo
  {author} {\bibfnamefont {T.}~\bibnamefont {Dent}},\ and\ \bibinfo {author}
  {\bibfnamefont {E.}~\bibnamefont {Barausse}},\ }\bibfield  {title} {\bibinfo
  {title} {{Reconstructing the LISA massive black hole binary population via
  iterative kernel density estimation}},\ }\href
  {https://doi.org/10.1103/PhysRevD.111.063051} {\bibfield  {journal} {\bibinfo
   {journal} {Phys. Rev. D}\ }\textbf {\bibinfo {volume} {111}},\ \bibinfo
  {pages} {063051} (\bibinfo {year} {2025}{\natexlab{a}})},\ \Eprint
  {https://arxiv.org/abs/2410.17056} {arXiv:2410.17056 [gr-qc]} \BibitemShut
  {NoStop}%
\bibitem [{\citenamefont {Sadiq}\ \emph
  {et~al.}(2025{\natexlab{b}})\citenamefont {Sadiq}, \citenamefont {Dent},\
  and\ \citenamefont {Lorenzo-Medina}}]{Sadiq:2025aog}%
  \BibitemOpen
  \bibfield  {author} {\bibinfo {author} {\bibfnamefont {J.}~\bibnamefont
  {Sadiq}}, \bibinfo {author} {\bibfnamefont {T.}~\bibnamefont {Dent}},\ and\
  \bibinfo {author} {\bibfnamefont {A.}~\bibnamefont {Lorenzo-Medina}},\
  }\bibfield  {title} {\bibinfo {title} {{Probing evolution in the black hole
  spectrum with gravitational waves catalogs}},\ }\href
  {https://doi.org/10.1103/j9fq-nkl3} {\bibfield  {journal} {\bibinfo
  {journal} {Phys. Rev. D}\ }\textbf {\bibinfo {volume} {112}},\ \bibinfo
  {pages} {083028} (\bibinfo {year} {2025}{\natexlab{b}})},\ \Eprint
  {https://arxiv.org/abs/2502.06451} {arXiv:2502.06451 [gr-qc]} \BibitemShut
  {NoStop}%
\bibitem [{\citenamefont {Sadiq}\ \emph
  {et~al.}(2025{\natexlab{c}})\citenamefont {Sadiq}, \citenamefont {Dent},\
  and\ \citenamefont {Lorenzo-Medina}}]{Sadiq:2025vly}%
  \BibitemOpen
  \bibfield  {author} {\bibinfo {author} {\bibfnamefont {J.}~\bibnamefont
  {Sadiq}}, \bibinfo {author} {\bibfnamefont {T.}~\bibnamefont {Dent}},\ and\
  \bibinfo {author} {\bibfnamefont {A.}~\bibnamefont {Lorenzo-Medina}},\
  }\bibfield  {title} {\bibinfo {title} {{Seeking spinning subpopulations of
  black hole binaries via iterative density estimation}},\ }\href
  {https://doi.org/10.1103/117r-lsw2} {\bibfield  {journal} {\bibinfo
  {journal} {Phys. Rev. D}\ }\textbf {\bibinfo {volume} {112}},\ \bibinfo
  {pages} {123054} (\bibinfo {year} {2025}{\natexlab{c}})},\ \Eprint
  {https://arxiv.org/abs/2506.02250} {arXiv:2506.02250 [astro-ph.HE]}
  \BibitemShut {NoStop}%
\bibitem [{\citenamefont {Dent}\ \emph {et~al.}(2026)\citenamefont {Dent},
  \citenamefont {Sadiq}, \citenamefont {Lorenzo-Medina}, \citenamefont
  {Bustillo},\ and\ \citenamefont {Lundgren}}]{Dent:2026bmy}%
  \BibitemOpen
  \bibfield  {author} {\bibinfo {author} {\bibfnamefont {T.}~\bibnamefont
  {Dent}}, \bibinfo {author} {\bibfnamefont {J.}~\bibnamefont {Sadiq}},
  \bibinfo {author} {\bibfnamefont {A.}~\bibnamefont {Lorenzo-Medina}},
  \bibinfo {author} {\bibfnamefont {J.~C.}\ \bibnamefont {Bustillo}},\ and\
  \bibinfo {author} {\bibfnamefont {A.}~\bibnamefont {Lundgren}},\ }\bibfield
  {title} {\bibinfo {title} {{A three-dimensional atlas of the binary black
  hole population after GWTC-5}},\ }\href@noop {} {\  (\bibinfo {year}
  {2026})},\ \Eprint {https://arxiv.org/abs/2612.27030} {arXiv:2612.27030
  [astro-ph.HE]} \BibitemShut {NoStop}%
\bibitem [{\citenamefont {Abac}\ \emph
  {et~al.}(2026{\natexlab{c}})\citenamefont {Abac} \emph
  {et~al.}}]{LIGOScientific:2025slb}%
  \BibitemOpen
  \bibfield  {author} {\bibinfo {author} {\bibfnamefont {A.~G.}\ \bibnamefont
  {Abac}} \emph {et~al.} (\bibinfo {collaboration} {LIGO Scientific, VIRGO,
  KAGRA}),\ }\bibfield  {title} {\bibinfo {title} {{GWTC-4.0: Updating the
  Gravitational-Wave Transient Catalog with Observations from the First Part of
  the Fourth LIGO-Virgo-KAGRA Observing Run}},\ }\href
  {https://doi.org/10.3847/2041-8213/ae2c74} {\bibfield  {journal} {\bibinfo
  {journal} {Astrophys. J. Lett.}\ }\textbf {\bibinfo {volume} {1004}},\
  \bibinfo {pages} {L22} (\bibinfo {year} {2026}{\natexlab{c}})},\ \Eprint
  {https://arxiv.org/abs/2508.18082} {arXiv:2508.18082 [gr-qc]} \BibitemShut
  {NoStop}%
\bibitem [{\citenamefont {Abac}\ \emph
  {et~al.}(2026{\natexlab{d}})\citenamefont {Abac} \emph
  {et~al.}}]{LIGOScientific:2026sit}%
  \BibitemOpen
  \bibfield  {author} {\bibinfo {author} {\bibfnamefont {A.~G.}\ \bibnamefont
  {Abac}} \emph {et~al.} (\bibinfo {collaboration} {LIGO Scientific, VIRGO,
  KAGRA}),\ }\bibfield  {title} {\bibinfo {title} {{GWTC-5.0: An Introduction
  to Version 5.0 of the Gravitational-Wave Transient Catalog}},\ }\href@noop {}
  {\  (\bibinfo {year} {2026}{\natexlab{d}})},\ \Eprint
  {https://arxiv.org/abs/2605.27223} {arXiv:2605.27223 [gr-qc]} \BibitemShut
  {NoStop}%
\bibitem [{\citenamefont {Abac}\ \emph
  {et~al.}(2026{\natexlab{e}})\citenamefont {Abac} \emph
  {et~al.}}]{LIGOScientific:2026wfs}%
  \BibitemOpen
  \bibfield  {author} {\bibinfo {author} {\bibfnamefont {A.~G.}\ \bibnamefont
  {Abac}} \emph {et~al.} (\bibinfo {collaboration} {LIGO Scientific, VIRGO,
  KAGRA}),\ }\bibfield  {title} {\bibinfo {title} {{GWTC-5.0: Observations from
  the Second Part of the Fourth LIGO-Virgo-KAGRA Observing Run and Updates to
  the Gravitational-Wave Transient Catalog}},\ }\href@noop {} {\  (\bibinfo
  {year} {2026}{\natexlab{e}})},\ \Eprint {https://arxiv.org/abs/2605.27225}
  {arXiv:2605.27225 [gr-qc]} \BibitemShut {NoStop}%
\bibitem [{\citenamefont {Rubin}(1981)}]{Rubin1981}%
  \BibitemOpen
  \bibfield  {author} {\bibinfo {author} {\bibfnamefont {D.~B.}\ \bibnamefont
  {Rubin}},\ }\bibfield  {title} {\bibinfo {title} {The bayesian bootstrap},\
  }\href {http://www.jstor.org/stable/2240875} {\bibfield  {journal} {\bibinfo
  {journal} {The Annals of Statistics}\ }\textbf {\bibinfo {volume} {9}},\
  \bibinfo {pages} {130} (\bibinfo {year} {1981})}\BibitemShut {NoStop}%
\bibitem [{\citenamefont {Isi}\ \emph {et~al.}(2019)\citenamefont {Isi},
  \citenamefont {Chatziioannou},\ and\ \citenamefont {Farr}}]{Isi:2019asy}%
  \BibitemOpen
  \bibfield  {author} {\bibinfo {author} {\bibfnamefont {M.}~\bibnamefont
  {Isi}}, \bibinfo {author} {\bibfnamefont {K.}~\bibnamefont {Chatziioannou}},\
  and\ \bibinfo {author} {\bibfnamefont {W.~M.}\ \bibnamefont {Farr}},\
  }\bibfield  {title} {\bibinfo {title} {{Hierarchical test of general
  relativity with gravitational waves}},\ }\href
  {https://doi.org/10.1103/PhysRevLett.123.121101} {\bibfield  {journal}
  {\bibinfo  {journal} {Phys. Rev. Lett.}\ }\textbf {\bibinfo {volume} {123}},\
  \bibinfo {pages} {121101} (\bibinfo {year} {2019})},\ \Eprint
  {https://arxiv.org/abs/1904.08011} {arXiv:1904.08011 [gr-qc]} \BibitemShut
  {NoStop}%
\bibitem [{\citenamefont {Magee}\ \emph {et~al.}(2024)\citenamefont {Magee},
  \citenamefont {Isi}, \citenamefont {Payne}, \citenamefont {Chatziioannou},
  \citenamefont {Farr}, \citenamefont {Pratten},\ and\ \citenamefont
  {Vitale}}]{Magee:2023muf}%
  \BibitemOpen
  \bibfield  {author} {\bibinfo {author} {\bibfnamefont {R.}~\bibnamefont
  {Magee}}, \bibinfo {author} {\bibfnamefont {M.}~\bibnamefont {Isi}}, \bibinfo
  {author} {\bibfnamefont {E.}~\bibnamefont {Payne}}, \bibinfo {author}
  {\bibfnamefont {K.}~\bibnamefont {Chatziioannou}}, \bibinfo {author}
  {\bibfnamefont {W.~M.}\ \bibnamefont {Farr}}, \bibinfo {author}
  {\bibfnamefont {G.}~\bibnamefont {Pratten}},\ and\ \bibinfo {author}
  {\bibfnamefont {S.}~\bibnamefont {Vitale}},\ }\bibfield  {title} {\bibinfo
  {title} {{Impact of selection biases on tests of general relativity with
  gravitational-wave inspirals}},\ }\href
  {https://doi.org/10.1103/PhysRevD.109.023014} {\bibfield  {journal} {\bibinfo
   {journal} {Phys. Rev. D}\ }\textbf {\bibinfo {volume} {109}},\ \bibinfo
  {pages} {023014} (\bibinfo {year} {2024})},\ \Eprint
  {https://arxiv.org/abs/2311.03656} {arXiv:2311.03656 [gr-qc]} \BibitemShut
  {NoStop}%
\bibitem [{\citenamefont {Isi}\ \emph {et~al.}(2022)\citenamefont {Isi},
  \citenamefont {Farr},\ and\ \citenamefont {Chatziioannou}}]{Isi:2022cii}%
  \BibitemOpen
  \bibfield  {author} {\bibinfo {author} {\bibfnamefont {M.}~\bibnamefont
  {Isi}}, \bibinfo {author} {\bibfnamefont {W.~M.}\ \bibnamefont {Farr}},\ and\
  \bibinfo {author} {\bibfnamefont {K.}~\bibnamefont {Chatziioannou}},\
  }\bibfield  {title} {\bibinfo {title} {{Comparing Bayes factors and
  hierarchical inference for testing general relativity with gravitational
  waves}},\ }\href {https://doi.org/10.1103/PhysRevD.106.024048} {\bibfield
  {journal} {\bibinfo  {journal} {Phys. Rev. D}\ }\textbf {\bibinfo {volume}
  {106}},\ \bibinfo {pages} {024048} (\bibinfo {year} {2022})},\ \Eprint
  {https://arxiv.org/abs/2204.10742} {arXiv:2204.10742 [gr-qc]} \BibitemShut
  {NoStop}%
\bibitem [{\citenamefont {Dhani}\ \emph {et~al.}(2025)\citenamefont {Dhani},
  \citenamefont {Gair},\ and\ \citenamefont {Buonanno}}]{Dhani:2025xgt}%
  \BibitemOpen
  \bibfield  {author} {\bibinfo {author} {\bibfnamefont {A.}~\bibnamefont
  {Dhani}}, \bibinfo {author} {\bibfnamefont {J.}~\bibnamefont {Gair}},\ and\
  \bibinfo {author} {\bibfnamefont {A.}~\bibnamefont {Buonanno}},\ }\bibfield
  {title} {\bibinfo {title} {{The fault in our sirens: Hierarchical diagnosis
  of waveform systematics in Hubble-Lema{\^\i}tre constant measurements}},\
  }\href@noop {} {\  (\bibinfo {year} {2025})},\ \Eprint
  {https://arxiv.org/abs/2507.11278} {arXiv:2507.11278 [gr-qc]} \BibitemShut
  {NoStop}%
\bibitem [{\citenamefont {Abac}\ \emph
  {et~al.}(2026{\natexlab{f}})\citenamefont {Abac} \emph
  {et~al.}}]{LIGOScientific:2025wao}%
  \BibitemOpen
  \bibfield  {author} {\bibinfo {author} {\bibfnamefont {A.~G.}\ \bibnamefont
  {Abac}} \emph {et~al.} (\bibinfo {collaboration} {LIGO Scientific, Virgo,
  KAGRA}),\ }\bibfield  {title} {\bibinfo {title} {{Black Hole Spectroscopy and
  Tests of General Relativity with GW250114}},\ }\href
  {https://doi.org/10.1103/6c61-fm1n} {\bibfield  {journal} {\bibinfo
  {journal} {Phys. Rev. Lett.}\ }\textbf {\bibinfo {volume} {136}},\ \bibinfo
  {pages} {041403} (\bibinfo {year} {2026}{\natexlab{f}})},\ \Eprint
  {https://arxiv.org/abs/2509.08099} {arXiv:2509.08099 [gr-qc]} \BibitemShut
  {NoStop}%
\bibitem [{\citenamefont {Payne}\ \emph {et~al.}(2023)\citenamefont {Payne},
  \citenamefont {Isi}, \citenamefont {Chatziioannou},\ and\ \citenamefont
  {Farr}}]{Payne:2023kwj}%
  \BibitemOpen
  \bibfield  {author} {\bibinfo {author} {\bibfnamefont {E.}~\bibnamefont
  {Payne}}, \bibinfo {author} {\bibfnamefont {M.}~\bibnamefont {Isi}}, \bibinfo
  {author} {\bibfnamefont {K.}~\bibnamefont {Chatziioannou}},\ and\ \bibinfo
  {author} {\bibfnamefont {W.~M.}\ \bibnamefont {Farr}},\ }\bibfield  {title}
  {\bibinfo {title} {{Fortifying gravitational-wave tests of general relativity
  against astrophysical assumptions}},\ }\href
  {https://doi.org/10.1103/PhysRevD.108.124060} {\bibfield  {journal} {\bibinfo
   {journal} {Phys. Rev. D}\ }\textbf {\bibinfo {volume} {108}},\ \bibinfo
  {pages} {124060} (\bibinfo {year} {2023})},\ \Eprint
  {https://arxiv.org/abs/2309.04528} {arXiv:2309.04528 [gr-qc]} \BibitemShut
  {NoStop}%
\bibitem [{\citenamefont {Mould}\ \emph
  {et~al.}(2026{\natexlab{b}})\citenamefont {Mould}, \citenamefont {Tenorio},\
  and\ \citenamefont {Gerosa}}]{Mould:2026nle}%
  \BibitemOpen
  \bibfield  {author} {\bibinfo {author} {\bibfnamefont {M.}~\bibnamefont
  {Mould}}, \bibinfo {author} {\bibfnamefont {R.}~\bibnamefont {Tenorio}},\
  and\ \bibinfo {author} {\bibfnamefont {D.}~\bibnamefont {Gerosa}},\
  }\bibfield  {title} {\bibinfo {title} {{Gravitational-wave astronomy requires
  population-informed parameter estimation}},\ }\href
  {https://doi.org/10.1103/blhd-ktbf} {\bibfield  {journal} {\bibinfo
  {journal} {Phys. Rev. D}\ }\textbf {\bibinfo {volume} {114}},\ \bibinfo
  {pages} {L021302} (\bibinfo {year} {2026}{\natexlab{b}})},\ \Eprint
  {https://arxiv.org/abs/2604.15885} {arXiv:2604.15885 [gr-qc]} \BibitemShut
  {NoStop}%
\end{thebibliography}%

\acrodef{GW}{gravitational-wave}
\acrodef{GR}{general relativity}
\acrodef{GWTC}{Gravitational-Wave Transient Catalog}
\acrodef{LVK}{LIGO-Virgo-KAGRA}
\acrodef{BBH}{binary black hole}

\end{document}